\documentclass[lettersize,journal]{IEEEtran}
\usepackage{amsmath,amsfonts}
\usepackage{dsfont}
\usepackage{algorithmic}
\usepackage{algorithm}
\usepackage{array}
\usepackage[caption=false,font=normalsize,labelfont=sf,textfont=sf]{subfig}
\usepackage{textcomp}
\usepackage{stfloats}
\usepackage{url}
\usepackage{verbatim}
\usepackage{graphicx}
\usepackage{siunitx}
\usepackage{comment}
\usepackage{multirow}
\usepackage{makecell}
\usepackage{hyperref}
\usepackage{tikz}
\usetikzlibrary{positioning, arrows.meta, calc, shapes.geometric, backgrounds}

\def\BibTeX{{\rm B\kern-.05em{\sc i\kern-.025em b}\kern-.08em
    T\kern-.1667em\lower.7ex\hbox{E}\kern-.125emX}}
\usepackage{balance}
\usepackage{acro}

\DeclareAcronym{3G}{short = 3G , long = third generation}
\DeclareAcronym{3GPP}{short = 3GPP , long = Third Generation Partnership Project}
\DeclareAcronym{4G}{short = 4G , long = fourth generation}
\DeclareAcronym{5G}{short = 5G , long = fifth generation}
\DeclareAcronym{6G}{short = 6G , long = sixth generation}

\DeclareAcronym{AoA}{short = AoA , long = angle of arrival}
\DeclareAcronym{AoD}{short = AoD , long = angle of departure}
\DeclareAcronym{AS}{short = AS , long = acceleration structure}
\DeclareAcronym{AGR}{short = AGR , long = adaptive grid refinement}

\DeclareAcronym{BBU}{short = BBU ,  long = baseband unit}
\DeclareAcronym{BS}{short = BS ,  long = base station}

\DeclareAcronym{CN}{short = CN , long = core network}
\DeclareAcronym{CPU}{short = CPU , long = central processing unit}
\DeclareAcronym{CH}{short = CH , long = closest hit}
\DeclareAcronym{CSI}{short = CSI , long = channel state information}
\DeclareAcronym{CDF}{short = CDF , long = cumulative distribution function}
\DeclareAcronym{CI}{short = CI , long = close-in}

\DeclareAcronym{EIRP}{short = EIRP , long = effective isotropic radiated power}
\DeclareAcronym{eMBB}{short = eMBB , long = enhanced mobile broadband}
\DeclareAcronym{EMF}{short = EMF , long = electromagnetic field}
\DeclareAcronym{EM}{short = EM , long = electromagnetic}
\DeclareAcronym{ETSI}{short = ETSI , long = European Telecommunications Standards Institute}
\DeclareAcronym{E-field}{short = E-field , long = electric field}
\DeclareAcronym{EI}{short = EI , long = exposure index}

\DeclareAcronym{FCC}{short = FCC , long = Federal Communications Commission}
\DeclareAcronym{FDD}{short = FDD , long = frequency division duplex}
\DeclareAcronym{FR1}{short = FR1 , long = frequency range 1}
\DeclareAcronym{FR2}{short = FR2 , long = frequency range 2}
\DeclareAcronym{FSPL}{short = FSPL , long = free-space path loss}

\DeclareAcronym{GO}{short = GO , long = geometrical optics}
\DeclareAcronym{GPU}{short = GPU , long = graphics processor unit}
\DeclareAcronym{GAS}{short = GAS , long = geometry acceleration structure}
\DeclareAcronym{GA}{short = GA , long = genetic algorithm}

\DeclareAcronym{HDII}{short = HDII , long = half-distance insersion and interpolation}
\DeclareAcronym{ICES}{short = ICES , long = International Committee on Electromagnetic Safety}
\DeclareAcronym{ICNIRP}{short = ICNIRP , long = International Commission on Non-Ionizing Radiation Protection}
\DeclareAcronym{IEC}{short = IEC , long = International Electrotechnical Commission}
\DeclareAcronym{IEEE}{short = IEEE , long = Institute of Electrical and Electronics Engineers}
\DeclareAcronym{IMT}{short = IMT , long = International Mobile Telecommunications}
\DeclareAcronym{IoT}{short = IoT , long = Internet of Things}
\DeclareAcronym{ITU}{short = ITU , long = International Telecommunication Union}
\DeclareAcronym{IHE}{short = IHE , long = Institute of Radio Frequency Engineering and Electronics}
\DeclareAcronym{IS}{short = IS , long = intersection}

\DeclareAcronym{KIT}{short = KIT , long = Karlsruhe Institute of Technology}

\DeclareAcronym{LoS}{short = LoS , long = line-of-sight}
\DeclareAcronym{LTE}{short = LTE , long = long term evolution}

\DeclareAcronym{mMIMO}{short = mMIMO , long = massive multiple input multiple output}
\DeclareAcronym{mmWave}{short = mmWave , long = millimeter wave}
\DeclareAcronym{mRRH}{short = mRRH , long = micro-RRH}
\DeclareAcronym{MSS}{short = MSS , long = mobile satellite service}
\DeclareAcronym{MIMO}{short = MIMO , long = multiple input multiple output}
\DeclareAcronym{MADS}{short = MADS , long = mesh adaptive direct search}
\DeclareAcronym{MRT}{short = MRT , long =  maximum ratio transmission}
\DeclareAcronym{MC}{short = MC , long =  Monte Carlo}
\DeclareAcronym{MMSE}{short = MMSE , long =  minimum mean square error}

\DeclareAcronym{NCRP}{short = NCRP , long = National Council on Radiation Protection and Measurements}
\DeclareAcronym{NG-RAN}{short = NG-RAN , long = next generation radio access network}
\DeclareAcronym{NR}{short = NR , long = new radio}
\DeclareAcronym{NSA}{short = NSA , long = non-stand-alone}
\DeclareAcronym{NTN}{short = NTN , long = non-terrestrial network}
\DeclareAcronym{NM}{short = NM , long = Nelder-Mead}
\DeclareAcronym{NLoS}{short = NLoS , long = non line-of-sight}

\DeclareAcronym{OSM}{short = OSM , long = OpenStreetMap}

\DeclareAcronym{PBCH}{short = PBCH , long = physical broadcast channel}
\DeclareAcronym{PCI}{short = PCI , long = physical cell ID}
\DeclareAcronym{PDSCH}{short = PDSCH , long = physical downlink shared channel}
\DeclareAcronym{pRRH}{short = pRRH , long = pico-RRH}
\DeclareAcronym{PTX}{short = PTX , long = parallel thread execution}
\DeclareAcronym{PDP}{short = PDP , long = power delay profile}
\DeclareAcronym{PLE}{short = PLE , long = path loss exponent}
\DeclareAcronym{PRF}{short = PRF , long =  power reduction factor}
\DeclareAcronym{PPP}{short = PPP , long =  Poisson Point Process}

\DeclareAcronym{QoE}{short = QoE , long =  quality of experience }
\DeclareAcronym{QoS}{short = QoS , long =  quality of service }

\DeclareAcronym{RAN}{short = RAN , long = radio access network}
\DeclareAcronym{RAT}{short = RAT , long = radio access technology}
\DeclareAcronym{RF}{short = RF , long = radio frequency}
\DeclareAcronym{RRH}{short = RRH , long = remote radio heads}
\DeclareAcronym{RSS}{short = RSS , long = root sum square}
\DeclareAcronym{RL}{short = RL , long = ray-launching}
\DeclareAcronym{RT}{short = RT , long = ray-tracing}
\DeclareAcronym{Rx}{short = Rx , long = receiver}
\DeclareAcronym{RMSE}{short = RMSE , long = root mean squared error}
\DeclareAcronym{RSSI}{short = RSSI , long = received signal strength indicator}
\DeclareAcronym{RSRP}{short = RSRP , long = reference signal received power}
\DeclareAcronym{RMS}{short = RMS , long = root mean square}
\DeclareAcronym{RIS}{short = RIS , long = reconfigurable intelligent surface}

\DeclareAcronym{SA}{short = SA , long = spectrum analyzer}
\DeclareAcronym{SAN}{short = SAN ,  long = satellite access node}
\DeclareAcronym{SAR}{short = SAR , long = specific absorption rate}
\DeclareAcronym{SSB}{short = SSB , long = synchronization signal block}
\DeclareAcronym{SBR}{short = SBR , long = shoot and bouncing ray}
\DeclareAcronym{SBT}{short = SBT , long = shader binding table}
\DeclareAcronym{std}{short = std , long = standard deviation}
\DeclareAcronym{SIR}{short = SIR , long = signal-to-interference ratio}
\DeclareAcronym{SNR}{short = SNR , long = signal-to-noise ratio}
\DeclareAcronym{SINR}{short = SINR , long = signal-to-interference-plus-noise ratio}
\DeclareAcronym{SG}{short = SG , long = stochastic-geometry}
\DeclareAcronym{SS-RSRP}{short = SS-RSRP , long = Synchronization Signals - Reference Signal Received Power}

\DeclareAcronym{TDD}{short = TDD , long = time division duplex}
\DeclareAcronym{THz}{short = THz , long = terahertz}
\DeclareAcronym{TN}{short = TN , long = terrestrial network}
\DeclareAcronym{TUK}{short = TUK, long = Technische Universit\"at Kaiserslautern}
\DeclareAcronym{Tx}{short = Tx , long = transmitter}

\DeclareAcronym{UAS}{short = UAS , long = unmanned aerial system }
\DeclareAcronym{UE}{short = UE , long = user equipment}
\DeclareAcronym{UTD}{short = UTD , long = uniform theory of diffraction}
\DeclareAcronym{UAV}{short = UAV , long = unmanned aerial vehicle}

\DeclareAcronym{VSAT}{short = VSAT , long = very small aperture terminal }
\DeclareAcronym{VPL}{short = VPL , long = vertical-plane-launch}

\DeclareAcronym{WHO}{short = WHO , long = World Health Organization}

\DeclareAcronym{ZF}{short = ZF , long = zero-forcing}

\usepackage{fancyhdr}
\fancypagestyle{empty}{fancy}

\begin{document}

\title{An Efficient Prediction-Based Optimization Framework for EMF-Aware BS Deployment in Real-World Urban Scenarios}
\author{Xueyun Long,~\IEEEmembership{Graduate Student Member,~IEEE,} Yueheng Li,~\IEEEmembership{Member,~IEEE,} Mario Pauli,~\IEEEmembership{Senior Member,~IEEE,} Martin Marcks, and Thomas Zwick,~\IEEEmembership{Fellow,~IEEE}
\vspace{-1.7\baselineskip}}


\maketitle
\begin{abstract}

Future wireless communication networks are expected to provide ubiquitous connectivity for massive user equipments (UEs), necessitating a substantial increase in the deployment of base stations (BSs) to enhance network capacity and coverage. However, denser BS deployments elevate radio-frequency electromagnetic field (EMF) exposure, which has to be carefully considered to mitigate potential health risks. Meeting such growing demand for EMF-aware BS deployment necessitates technological breakthroughs in two key aspects, specifically, an accurate electric field (E-field) strength prediction under practical BS signal transmission configurations, and a deployment optimization strategy which is transferable to unseen regions without redundant retraining for future network expansion. To this end, an efficient prediction-based optimization framework is proposed in this paper. Initially, an Orientation-Conditioned Residual U-Net (OCRU-Net) is developed with a backbone that extracts shared spatial features of BS position and propagation environment, which jointly govern propagation paths and their associated E-field magnitudes. A decoder then adapts these features to antenna orientation through globally gated expert fusion capturing variant multipath contributions, enhancing E-field prediction accuracy. Subsequently, an actor-critic agent is trained across different deployment regions to score each candidate position according to the EMF exposure and coverage condition, thereby learning a shared evaluation rule that underpins a transferable deployment strategy. Simulation results present that the proposed E-field predictor achieves the lowest prediction error in comparison to the benchmarks. Combined with the actor-critic agent, the framework consistently produces coverage-compliant BS deployments with minimal EMF exposure across both training and unseen regions, while bypassing the iterative optimization required for each prospective deployment region.

\end{abstract}

\vspace{-0.8\baselineskip}
\section{Introduction}
\label{sec:introduction}

Emerging applications such as vehicle-to-everything (V2X) communications, augmented reality (AR) enhanced tourism and navigation are driving demand for ubiquitous coverage in urban wireless networks, prompting a substantial increase in the deployment of base stations (BSs). However, denser BS deployments, particularly in residential areas, have raised health concerns regarding radio-frequency electromagnetic field (EMF) exposure. As a regulation, the International Commission on Non-Ionizing Radiation Protection (ICNIRP) specifies restrictions and reference levels of EMF exposure in its guidelines \cite{international1998guidelines}. However, in modern cellular networks, beamforming is widely adopted to improve quality of service (QoS) by concentrating transmit power in selected directions. As beams are rapidly switch between different users or track moving users, they produce localized, time-varying peaks in EMF exposure, further heightening public apprehension \cite{stop5g}. In this context, there is growing demand in network planning for optimizing coverage-compliant BS deployments to minimize EMF exposure.

Addressing this demand involves two key technical aspects. The first one lies in the accurate and computationally efficient derivation of electric field (E-field) strength for EMF exposure assessment, since deployment optimization requires evaluating numerous combinations of different deployment parameters. Although empirical channel models such as the COST-231 models used in \cite{crainic2006tackling, shen2022efficient} provide simple derivations with low computational cost, their limited accuracy restrict their applicability to BS deployment planning in real-world scenarios. 
Alternatively, by explicitly accounting for the geometry and material properties of the environment, deterministic channel models provide a reliable basis for accurate E-field strength calculation. To this end, ray-tracing \cite{fugen2006capability} and ray-launching (RL) \cite{felbecker2012electromagnetic,9753133} tools are available. In our previous work \cite{long2026jointbsdeploymentpower}, an in-house RL tool was developed and validated against measurements. However, deterministic channel simulation in complex real-world urban environments remains computationally demanding, limiting its practical applicability to BS deployments over large geographical areas. To alleviate this, a promising approach is to train a neural network (NN) using data generated by deterministic channel simulations to learn the mapping from environmental information and BS configuration to E-field strength, enabling rapid predictions. Various NN architectures have been developed, including the convolution-based RadioUNet \cite{levie2021radiounet}, the encoder-decoder PMNet with atrous convolutions \cite{lee2024scalable}, and the hybrid Transformer and convolution based RMTransformer \cite{li2025rmtransformer}. 
While these methods provide useful propagation predictions under isotropic BS antenna assumptions, incorporating practical BS transmission configurations, such as antenna orientation and beamforming, for more realistic EMF exposure assessment remains underexplored.

The second aspect lies in the BS deployment optimization algorithm, which determines the deployment parameters. Many existing studies have adopted heuristic or metaheuristic algorithms, such as the genetic algorithm (GA) in \cite{valavanis2014base}, the sparrow search algorithm with a random walk strategy in \cite{9633166}, and Codebook-Based Monte Carlo Tree Search in \cite{shen2022efficient}. Although these algorithms are flexible, they generally require a large number of iterative evaluations \cite{prasad20223}, making it difficult to meet the computational efficiency requirements of large-scale BS deployment. Another attracting approach is reinforcement learning, in which an agent learns from network performance feedback during offline training to develop a policy for rapidly selecting BS deployment parameters. 
For instance, an EMF-aware BS deployment algorithm based on a Deep Q-Network (DQN) framework was proposed in \cite{mallik2025emf}, and a proximal policy optimization (PPO)-based framework was introduced in \cite{lee2025autobs} to maximize network coverage and capacity. The authors in \cite{11737699} also proposed a PPO-based framework to jointly optimize two BS positions. However, all three methods require the number of BSs to be specified in advance. In further study, a hierarchical multi-agent PPO (HMAPPO) framework was developed in \cite{su2025jointly} to address this limitation, decomposing the problem into high-level position determination and low-level antenna configuration optimization. Nevertheless, these studies focus on evaluating deployment strategy within their training regions, while an efficient, transferable BS deployment strategy that can be directly applied to unseen regions without retraining has yet to be further investigated.

In summary, current research gaps highlight the necessity for two breakthroughs including an E-field strength prediction under practical BS signal transmission configurations, and a deployment optimization strategy which is transferable to unseen regions without retraining for future network expansion. To achieve them, this paper proposes an efficient prediction-based optimization framework for EMF-aware BS deployment in real-world urban scenarios. Specifically, the major contributions are described as follows:

\begin{itemize}
\item{An Orientation-Conditioned Residual U-Net (OCRU-Net) is designed for rapid and accurate E-field strength prediction with antenna orientation and transmit beamforming taken into account. Its residual U-Net backbone extracts spatial features of the BS position and propagation environment, while a decoder adapts these features to antenna orientation through globally gated expert feature fusion. The proposed OCRU-Net achieves the highest prediction accuracy among the considered baseline NNs.}
\item{A BS deployment optimization problem is formulated to minimize EMF exposure while guaranteeing coverage across various dynamic scenarios in which active UEs follow individual trajectories. For a comprehensive study, the formulation jointly considers practical BS operations, including actual transmit power, antenna orientations, and inter-cell interference. These considerations enhance the practical applicability of the proposed framework in real-world environments.}
\item{To efficiently handle the scenario-dependent coverage constraint, the problem is decomposed into an outer problem solved by reinforcement learning to optimize BS positions and antenna orientations and an inner problem solved numerically to determine the corresponding transmit powers. The actor-critic agent is trained using modified PPO-based algorithm across various deployment regions so that its shared actor learns to score each BS candidate based on EMF exposure and coverage conditions. Elite behavior cloning (BC) is further introduced to guide the policy toward low-exposure deployments. }
\item{Integrating the proposed predictor and optimization algorithm establishes an efficient prediction-based optimization framework for EMF-aware BS deployment. Compared with the baseline algorithms, the framework achieves the lowest EMF exposure while meeting coverage requirements and retains this advantage in an unseen region without retraining, demonstrating its transferability.}
\end{itemize}

The remainder of this paper is organized as follows. Section~\ref{sec:signal_problem} introduces the EMF exposure calculation in a multipath propagation scenario. Section~\ref{sec:Patch_U_net} demonstrates the OCRU-Net for predicting the E-field strength. Section~\ref{sec:proposed_framework} formulates the EMF-aware BS deployment optimization problem, and Section~\ref{sec:policy_general} presents the modified PPO-based actor-critic algorithm. Section~\ref{sec:numerical_res} provides the numerical results, and Section~\ref{sec:conc} concludes the paper.

\vspace{-1\baselineskip}
\section{EMF Exposure assessment Model}
\label{sec:signal_problem}
Since E-field strength is adopted as the EMF exposure metric in this paper, this section presents its calculation under multipath propagation. Several practical network behaviors are incorporated to provide a realistic EMF exposure assessment.

\subsection{E-field Calculation}
Considering a transmitter (Tx) located at the origin of the coordinate system, the total complex E-field strength at an arbitrary receiver position $\mathbf{q}_R=[x_R,y_R,z_R]$ is obtained by coherently superimposing the contributions of all $N_{\text{p}}$ resolved multipaths as follows
\begin{equation} 
\begin{aligned}
E_R(\mathbf{q}_R) &= \sum_{n=1}^{N_{\text{p}}}E_{R,n}\\ &= \sqrt{\frac{P_T G_T Z_{F0}}{2\pi}}\sum_{n=1}^{N_{\text{p}}}\alpha_n e^{-j k_0 s_n} C_T\!\left(\vartheta_{T,n},\varphi_{T,n}\right),
\end{aligned}
\label{eq:multipath_e_field} 
\end{equation} 
where $E_{R,n}$ denotes the complex received E-field contribution of the $n$-th path at $\mathbf{q}_R$ and the total E-field $E_R$ is used as the metric to evaluate EMF exposure as recommended in \cite{international1998guidelines}. The terms $P_T$, $G_T$, and $C_T(\vartheta_{T,n},\varphi_{T,n})$ represent the transmit power, the Tx antenna gain, and the normalized complex Tx antenna pattern along the azimuth and elevation angles of departure (AoD) specified by $(\vartheta_{T,n},\varphi_{T,n})$, respectively. Furthermore, $\alpha_n$ is the cumulative complex propagation coefficient of the $n$-th multipath and captures the amplitude attenuation and phase shifts caused by different propagation phenomena. The exponential term $e^{-j k_0 s_n}$ accounts for the phase accumulation over the path length $s_n$, where $k_0=2\pi/\lambda_0$ is the free-space wave number, $\lambda_0$ is the wavelength, and $Z_{F0}$ is the free-space wave impedance. For notational simplicity, the dependence of $\alpha_n$, $s_n$, $\vartheta_{T,n}$, and $\varphi_{T,n}$ on $\mathbf{q}_R$ is omitted. 

To identify the multipaths in \eqref{eq:multipath_e_field}, the deterministic channel simulation tool IHE-RL \cite{long2026jointbsdeploymentpower} is utilized, accounting for LoS propagation, reflections, diffraction up to the second order, and the dielectric properties of surrounding geometries. Its accuracy has been validated through simulations and measurements \cite{long2026jointbsdeploymentpower}. Consistent with 3GPP coverage and link-level analyses \cite{3gpp_tr38913_r18} and industry practice \cite{rekkas2025machine}, long-term channel coefficients are considered, with small-scale temporal fading averaged out in this paper. Then, the received power is obtained based on \eqref{eq:multipath_e_field}
\begin{equation}
    P_R(\mathbf{q}_R)
    = \frac{\lambda_0^2 G_R}
         {8\pi Z_{F0}}
    \left|
        \sum_{n=1}^{N_{\text{p}}}
        C_R\!\left(
            \vartheta_{R,n},
            \varphi_{R,n}
        \right) \cdot
        E_{R,n}
    \right|^2,
    \label{eq:received_power}
\end{equation}
where $G_R$ and $C_R(\vartheta_{R,n},\varphi_{R,n})$ are the Rx antenna gain and the normalized complex Rx antenna pattern along the azimuth and elevation angles of arrival (AoA) specified by $(\vartheta_{R,n},\varphi_{R,n})$ of the $n$-th multipath, respectively. 

\subsection{Antenna Orientation and Beamforming}
\label{subsec:bf}
In practical systems, BSs employ antenna array with transmit beamforming to enhance received signal strength, while the array orientation affects the array gain along different multipaths. Therefore, both beamforming and orientation are incorporated into the effective channel model to evaluate their impact on received signal strength and EMF exposure. Specifically, each BS is equipped with a uniform planar array (UPA) whose elements lies in the local $yz$-plane, with its outward normal aligned with the local positive $x$-axis. The array orientation is represented by the azimuth angle $\theta_b$ and the downtilt angle $\beta_b$, following the coordinate definition illustrated in \cite{11368706}. The angle $\theta_b$ denotes the counterclock-wise rotation of the array normal from the global positive $x$-axis about the vertical axis, while $\beta_b$ denotes the subsequent right-handed rotation about the $y$-axis of the azimuth-rotated coordinate system. Upon this, the rotation matrix that transforms global directions into the local UPA coordinate system can be expressed as
\begin{equation}
\mathbf{R}(\theta_b,\beta_b)
=
\begin{bmatrix}
\cos\beta_b & 0 & -\sin\beta_b\\
0 & 1 & 0\\
\sin\beta_b & 0 & \cos\beta_b
\end{bmatrix}
\begin{bmatrix}
\cos\theta_b & \sin\theta_b & 0\\
-\sin\theta_b & \cos\theta_b & 0\\
0 & 0 & 1
\end{bmatrix}.
\label{eq:bs_orientation_rotation}
\end{equation}
Let $\mathbf{e}_{b,n}^{\mathrm{glob}}$ denote the unit departure direction vector of the $n$-th propagation path from BS $b$ in global coordinates. By calculating
\begin{equation}
[e_{b,n}^{x}, e_{b,n}^{y}, e_{b,n}^{z}]^{T}
=
\mathbf{R}(\theta_b,\beta_b)
\mathbf{e}_{b,n}^{\mathrm{glob}}
\label{eq:bs_local_path_direction}
\end{equation}
and
\begin{equation}
\vartheta_{T,n}
=
\arccos\!\left(e_{b,n}^{z}\right),
\quad
\varphi_{T,n}
=
\operatorname{actan}\!\left(e_{b,n}^{y}/e_{b,n}^{x}\right),
\label{eq:bs_local_departure_angles}
\end{equation}
the local AoD $(\vartheta_{T,n},\varphi_{T,n})$ incorporating the BS orientation
can be obtained and used to evaluate the transmit antenna pattern $C_T(\vartheta_{T,n},\varphi_{T,n})$ in the calculation of E-field \eqref{eq:multipath_e_field} and received power \eqref{eq:received_power}.

To provide a worst-case representation of the link performance, the Rx is assumed as a single omnidirectional antenna with $G_R = 1$ and $C_{R}(\vartheta_{R,n},\varphi_{R,n})= 1$, since a multi-antenna Rx could achieve higher received power without affecting the EMF exposure. Therefore, the channel coefficient between one Tx and one Rx antenna is calculated based on \eqref{eq:multipath_e_field} and \eqref{eq:received_power} as
\begin{equation}
\label{channel_response}
\begin{aligned}
h = \sqrt{{(\frac{\lambda_{0}}{4\pi})}^2 G_T} \sum_{n=1}^{N_{\text{p}}} \alpha_{n} C_{T}(\vartheta_{T,n},\varphi_{T,n}) e^{-j k_0 s_n},
\end{aligned}
\end{equation}
constructing the corresponding channel matrix $\mathbf{H}\in\mathbf{C}^{1\times N_{\text{tx}}}$ with $N_{\text{tx}}$ the number of transmit antenna.
Considering BS beamforming strategy in a path-based channel model, singular value decomposition (SVD) is a preferred representative method, yielding the effective channel coefficient including SVD-based beamforming at the BS
\begin{equation}
h_{\text{bf}} = \mathbf{H} \mathbf{F}_{\text{bf}},
\label{F_BF}
\end{equation}
where $\mathit{\mathbf{F}}_{\text{bf}}\in\mathbf{C}^{N_{\text{tx}}\times 1}$ is the BS beamforming vector. 

\subsection{Efficient EMF Exposure Evaluation of Deployment Region}
\label{subsec:effi_EMF_eva}
To deploy BSs within the considered area, the deployment region is first spatially discretized into a set of grid cells using the adaptive grid refinement (AGR) algorithm introduced in \cite{long2026jointbsdeploymentpower}, generating a set of sufficiently fine grid cells $\mathcal{G}=\{1,2,\ldots,G\}$ such that the channel characteristics remain approximately constant within each cell. Therefore, each grid cell $g\in\mathcal{G}$ is represented by its center position $\mathbf{q}_g=[x_g,y_g,z_g]$, which is treated as a virtual Rx location where $E_R(\mathbf{q}_g)$ and $P_R(\mathbf{q}_g)$ are evaluated. As mentioned in Section~\ref{sec:introduction}, despite the substantial computational acceleration of IHE-RL, obtaining $E_R(\mathbf{q}_g)$ and $P_R(\mathbf{q}_g)$ at all $\mathcal{G}$ for a given BS configuration still requires a non-negligible amount of time. To address this issue, a surrogate NN is trained to approximate the corresponding IHE-RL outputs, thereby enabling efficient channel prediction, with the network and training details described in Section~\ref{sec:Patch_U_net}. 

With the array downtilt fixed at $\beta_b=0$, each BS configuration $\boldsymbol{\Phi}_b=(\mathbf{q}_b,\theta_b)$ comprises the position $\mathbf{q}_b=[x_b,y_b,z_b]$ and azimuth orientation $\theta_b$ in Section~\ref{subsec:bf}. For each configuration, the trained NN predicts the reference E-field map $E_b^{\mathrm{ref}}(\mathbf{q}_g,\boldsymbol{\Phi}_b)$ over all $\mathbf{q}_g$. This map corresponds to BS transmission at the reference power $P_{\mathrm{ref}}$ using the beamforming defined in \eqref{F_BF}, with the UPA comprising $N_{\mathrm{tx}}=N_{\mathrm{tx,h}}\times N_{\mathrm{tx,v}}$ elements, where $N_{\mathrm{tx,h}}$ and $N_{\mathrm{tx,v}}$denotes the numbers of elements in the horizontal and vertical dimensions, respectively. Based on the NN predictor output, for an actual transmit power $p_{b}$, the E-field is scaled according to
\begin{equation}
    E_b\!\left(
        \mathbf{q}_g,\boldsymbol{\Phi}_{b}, p_b
    \right)
    = E_b^{\mathrm{ref}}\!\left(
        \mathbf{q}_g,\boldsymbol{\Phi}_{b}
    \right)
    \sqrt{\frac{p_{b}}{P_{\mathrm{ref}}}},
    \label{eq:scaled_bs_e_field}
\end{equation}
Similarly, the received power $P_R\left(\mathbf{q}_g,\boldsymbol{\Phi}_{b}, p_b\right)$ is calculated using \eqref{eq:received_power} and scaled. 

\vspace{2\baselineskip}
\subsection{Dynamic Scenario}
\label{subsec:dynamic_scen}
To capture the spatial and temporal variation in UE movement, a set of dynamic scenarios $\Omega=\{1,2,\ldots,N_{\Omega}\}$ is evaluated, where each scenario $\omega\in\Omega$ contains $K_\omega$ simultaneously active UEs, each following an individual trajectory. The trajectory of $k$-th UE in $\omega$-th scenario is represented on the grid cell introduced in Section~\ref{subsec:effi_EMF_eva} as $\mathcal{T}_{\omega,k} =\{\mathbf{q}_{\omega,k,t}|t=1,2,\ldots,T\}$, where $\mathbf{q}_{\omega,k,t}\in\{\mathbf{q}_g\mid g\in\mathcal{G}\}$ denotes the grid cell center occupied by the UE at the $t$-th time slot among a total of $T$ time slots. When multiple UEs are present, UE associations are specified by the commonly adopted maximum reference signal received power (RSRP) association rule. Accordingly, at each time slot, the UE located at $\mathbf{q}_{\omega,k,t}$ is associated with the BS offering the highest reference received power, or equivalently, reference E-field in \eqref{eq:scaled_bs_e_field}, as given by
\begin{equation}
\label{eq:ue_association}
    b_{\omega,k,t}^{\star}
    =
    \underset{b\in\mathcal{B}_{\mathrm{a}}}{\arg\max}\;
    E_b^{\mathrm{ref}}
    \left(
        \mathbf{q}_{\omega,k,t},\boldsymbol{\Phi}_{b}
    \right),
\end{equation}
where $\mathcal{B}_{\mathrm{a}}$ is the active BS set. The number of UEs served by $b$-th BS in $\omega$-th scenario at $t$-th time slot is then expressed as
\begin{equation}
\label{eq:associated_ue_number}
    L_{b,\omega,t}
    =
    \sum_{k=1}^{K_\omega}
    \mathds{1}\left\{b_{\omega,k,t}^{\star}=b\right\},
\end{equation}
where $\mathds{1}\{\cdot\}$ is the indicator function. 

\subsection{Load Dependent Transmit Power}
\label{subsec:actual_trans_power}
As UEs move and update their associations, the number of UEs served by each BS in \eqref{eq:associated_ue_number} varies over time in each dynamic scenario, affecting the traffic load and hence the instantaneous transmit power $p_{b,\omega,t}$ of each BS. Therefore, the required transmit power of each BS should be determined according to its time-varying number of associated UEs rather than assuming that the BS continuously transmits at its maximum power. Following the actual maximum approach specified in IEC 62232:2017 \cite{IEC62232_2017} and adopted in \cite{xu2021actual}, the power reduction factor (PRF) relates the actual time-averaged transmit power $\bar{p}_{b,\omega}=\frac{1}{T}\sum_{t=1}^{T}p_{b,\omega,t}$ to the maximum transmit power $p_{b,\max}^{\mathrm{req}}$ \cite{chiaraviglio2021health}
\begin{equation}
\label{eq:PRF}
   \alpha_{\text{PRF}} = \bar{p}_{b}/p_{b,\max}^{\mathrm{req}}.
\end{equation}
The statistical relationship between the average number of connected UEs, $\bar{L}_{b,\omega}=\frac{1}{T}\sum_{t=1}^{T}L_{b,\omega,t}$, and $\alpha_{\text{PRF}}$ is reported in \cite{10500988}. Accordingly, $\alpha_{\text{PRF}}$ is selected based on $\bar{L}_{b,\omega}$, and the requested maximum transmit power $p_{b,\max}^{\mathrm{req}}$ is obtained from \eqref{eq:PRF}.

\vspace{-1\baselineskip}
\subsection{Inter-cell Interference}
\label{subsec:interference}
When a BS simultaneously serves multiple UEs, its transmit power is assumed to be equally distributed, such that the E-field and received power from the serving BS $b_{\omega,k,t}^{\star}$ to the UE located at $\mathbf{q}_{\omega,k,t}$ are given by
\begin{equation}
\begin{aligned}
   E_{b^{\star},\omega,k,t}
    &=
    \frac{
        E_b\!\left(
            \mathbf{q}_{\omega,k,t},\boldsymbol{\Phi}_{b}, p_b
        \right)
    }{
        \sqrt{L_{b,\omega,t}}
    },\\
    P_{b^{\star},\omega,k,t}
    &=
    \frac{
        P_b\!\left(
            \mathbf{q}_{\omega,k,t},\boldsymbol{\Phi}_{b}, p_b
        \right)
    }{
        L_{b,\omega,t}
    },
\end{aligned}
\label{eq:shared_emf_and_received_power}
\end{equation}
where $b_{\omega,k,t}^{\star}$ is simplified as $b^{\star}$. However, while transmitting to its served UEs, each active BS inevitably radiates power toward UEs served by other BSs, thereby introducing inter-cell interference and degrading the received signal quality. This leakage is modeled using the leakage factor $\eta_{l}$ and the downlink signal-to-interference-plus-noise ratio (SINR) of the UE located at $\mathbf{q}_{\omega,k,t}$ is calculated as
\begin{equation}
    \gamma_{\omega,k,t}
    =
    \frac{
        P_{b^\star,\omega,k,t}
    }{
        P_{\mathrm{N}}
        +
        \eta_{l}
        \displaystyle
        \sum_{\substack{
            b\in\mathcal{B}_{\mathrm{a}}\\
            b\neq b_{\omega,k,t}^\star
        }}
        P_{b,\omega,k,t}
    },
    \label{eq:ue_sinr}
\end{equation}
where $P_{\mathrm{N}}$ is the noise power. Similarly, the E-field contributions from all active BSs are assumed to be independent and are therefore combined non-coherently
\begin{equation}
    E_{\omega,k,t}
    = \sqrt{E_{b^{\star},\omega,k,t}^{\,2}
    +
    \eta_{l}
    \sum_{\substack{
        b\in\mathcal{B}_{\mathrm{a}}\\
        b\neq b_{\omega,k,t}^\star
    }}
    E_{b,\omega,k,t}^{\,2}}\quad.
    \label{eq:total_ue_e_field}
\end{equation}
For each dynamic scenario $\omega$, the time-averaged EMF exposure of the $k$-th UE, expressed as the root-mean-square (RMS) E-field strength, is denoted by $\bar{E}_{\omega,k}$, and the average EMF exposure across all UEs is then defined as
\begin{equation}
   \bar{E}_{\omega}
    =
    \frac{1}{K_\omega}
    \sum_{k=1}^{K_\omega}
    \bar{E}_{\omega,k} = \frac{1}{K_\omega}
    \sum_{k=1}^{K_\omega}
    \sqrt{
        \frac{1}{T}
        \sum_{t=1}^{T}
        E_{\omega,k,t}^{2}} \quad.
    \label{eq:scenario_emf_metrics}
\end{equation}

\section{Framework overview}
\label{sec:framework}
\begin{figure}[h]
\centering
\includegraphics[width=3.4in, trim= 1mm 1mm 1mm 1mm,clip]{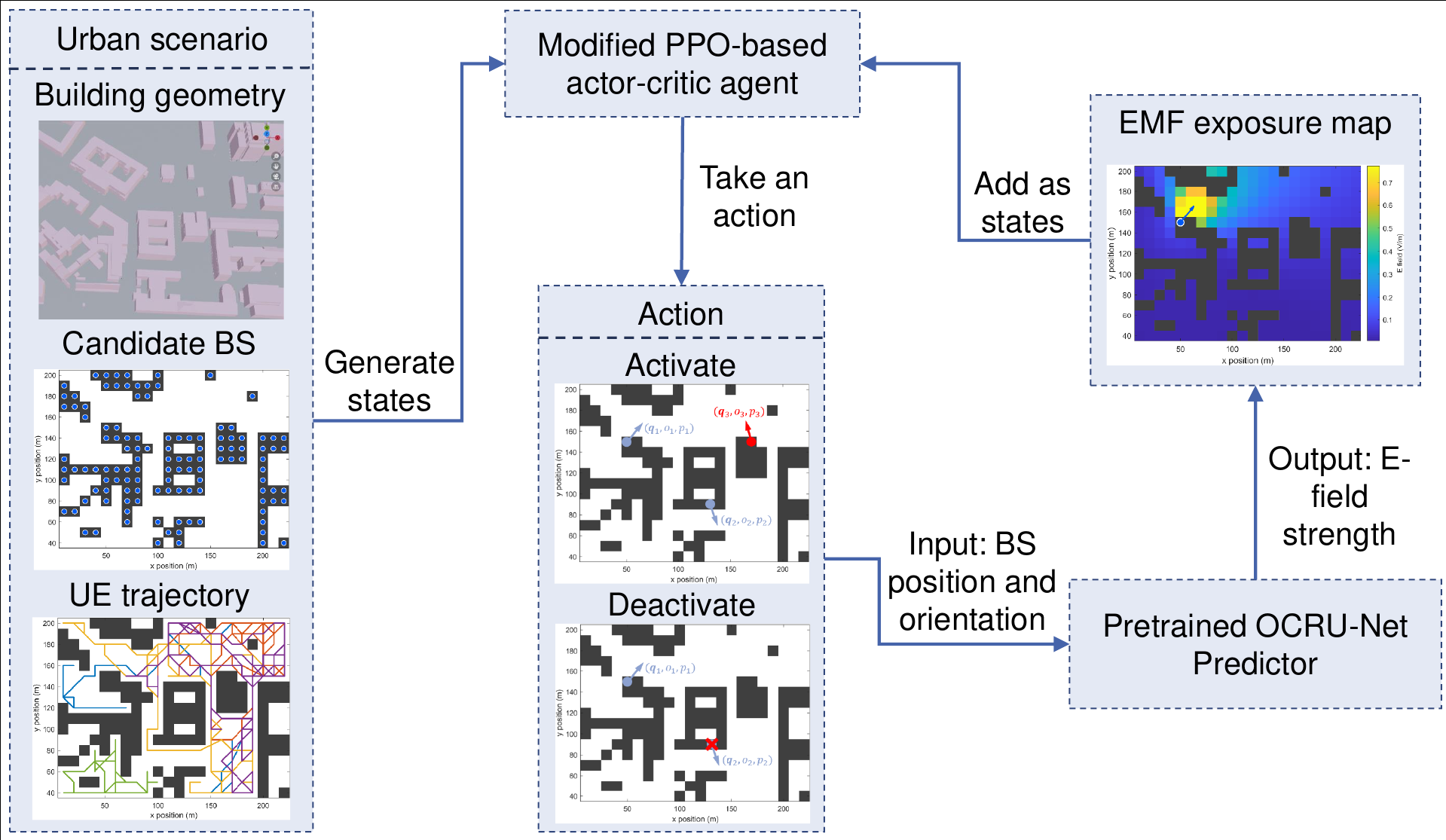}
\caption{Overall training procedure of the proposed prediction-based optimization framework for EMF-aware BS deployment.}
\label{fig:autobsdeploy}
\end{figure}

Before introducing the design details, the proposed framework is briefly presented and illustrated in Fig.~\ref{fig:autobsdeploy}, to provide a general idea of the procedure. Initially, the OCRU-Net is trained before deployment optimization and remains fixed throughout agent training. Given the current BS deployment, the pretrained OCRU-Net rapidly and accurately predicts the E-field map over the deployment area for each active BS according to its position and antenna orientation considering beamforming. Then, the predicted maps are aggregated to obtain the overall EMF exposure map and combined with urban scenario information, including building geometry, candidate BS locations, and different UE trajectories, to construct a comprehensive state representation. Based on this, the agent selects the next deployment action by either activating a BS at a candidate location with a specific antenna orientation and transmit power or deactivating an active BS. The updated deployment is then fed back to the OCRU-Net to refresh the EMF exposure map, forming a closed-loop optimization process. Through this iterative interaction across multiple deployment regions, the agent learns a transferable policy for selecting BS deployments that minimize EMF exposure.

\section{OCRU-Net for E-field Strength Prediction}
\label{sec:Patch_U_net}
As mentioned in Section~\ref{subsec:effi_EMF_eva}, a NN predictor is introduced to rapidly derive $E_b^{\mathrm{ref}}(\mathbf{q}_g,\boldsymbol{\Phi}_b)$, avoiding repeated deterministic channel simulations for different $\boldsymbol{\Phi}_b$. This section presents the proposed OCRU-Net, which combines residual spatial feature extraction with orientation conditioning and globally gated multi-expert feature fusion to model the joint influence of antenna orientation and the propagation environment on the EMF distribution.
\label{subsec:NN_network_architecture}
\begin{figure*}[!t]
\centering
\includegraphics[width=7.2in, trim= 1mm 1mm 1mm 1mm,clip]{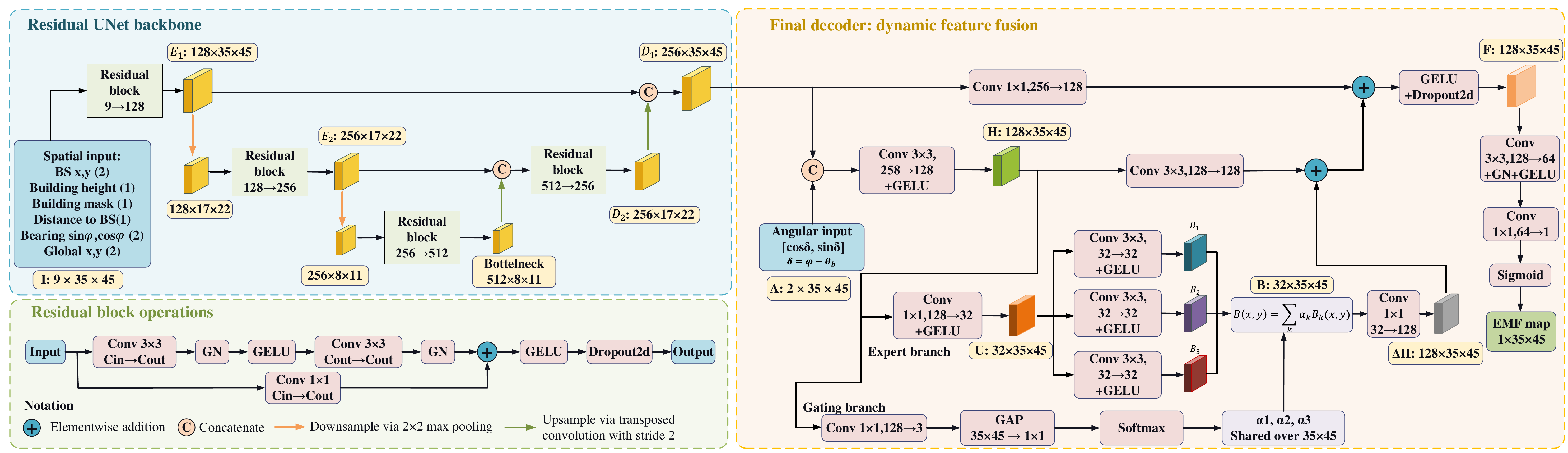}
\caption{Overall structure of the OCRU-Net.}
\label{fig:pa_unet_a}
\end{figure*}

\vspace{-1\baselineskip}
\subsection{Residual Unet Backbone}
\label{subsec:residual_encoder}
The proposed OCRU-Net follows the conventional U-Net encoder-decoder design \cite{ronneberger2015unetconvolutionalnetworksbiomedical}, with detailed feature map dimensions and transitions shown in Fig.~\ref{fig:pa_unet_a}. The input tensor $\mathbf{I}$ comprises the normalized BS coordinates, normalized building heights, a binary building mask, the normalized distance from the BS to each grid point, the sine and cosine of the bearing angle $\varphi$ from the BS to each grid point, and the normalized grid coordinates. These channels describe the propagation environment and the spatial relationship between the BS and the receiving grid positions. The encoder uses residual convolutional blocks \cite{alom2018recurrent} interleaved with max pooling to progressively form the bottleneck representation while helping retain low-level spatial details, particularly building boundaries that strongly influence the EMF exposure distribution. Within each residual block, convolutional features are normalized using group normalization (GN) and added to the projected shortcut features, followed by Gaussian Error Linear Unit (GELU) activation and spatial dropout. During decoding, transposed convolutions restore the spatial resolution, while concatenation with features from the corresponding encoder stages combines fine spatial details with contextual information. The resulting spatial representation $\mathbf{D}_1$ is subsequently combined with antenna orientation information in the final decoder fusion stage.

\vspace{-0.5\baselineskip}
\subsection{Orientation-Conditioned Dynamic Feature Fusion}
\label{subsec:oc_decoder}
For a specific BS position, the propagation paths and their associated E-field magnitude calculated by IHE-RL remain fixed, while different antenna orientations alter the contributions of these paths to the resulting E-field strength. This observation motivates introducing orientation information after the backbone has extracted the spatial representation $\mathbf{D}_1$. The antenna orientation is incorporated through the relative bearing of each receiving grid position, defined as $\delta = \varphi-\theta_b$, where $\varphi$ denotes the bearing angle from the BS to the grid position. For line-of-sight (LoS) propagation, $\delta$ coincides with the local azimuth AoD of the direct path and therefore provides an angular reference for the antenna array response. Its sine and cosine form the angular input $\mathbf{A}$ as in Fig.~\ref{fig:pa_unet_a}, providing a continuous and periodic representation. For grid positions reached exclusively through non-line-of-sight (NLOS) propagation, however, the departure directions of reflected or diffracted paths differ from the direct bearing towards the receiver, motivating joint processing of the angular input and spatial features to account for the influence of the propagation environment. Accordingly, $\mathbf{A}$ is concatenated with $\mathbf{D}_1$ and processed by a $3\times3$ convolution followed by GELU activation to obtain the conditioned representation $\mathbf{H}$.

Inspired by the mixture of experts framework \cite{jacobs1991adaptive}, the final decoder incorporates parallel convolutional experts that learn alternative nonlinear transformations of $\mathbf{H}$ to improve the flexibility of the joint spatial and angular feature representation. To adapt their combination to different BS positions and antenna orientations, a gating branch predicts weights from $\mathbf{H}$ to combine the expert feature maps, drawing on the principle of input-dependent weighting used in dynamic convolution \cite{chen2020dynamic}. The module is implemented as follows. The expert branch first projects $\mathbf{H}$ into a compact representation $\mathbf{U}$ and then processes $\mathbf{U}$ through three parallel convolutional experts that share the same architecture but have independent parameters. To determine how these expert features are combined, the gating branch generates three score maps from $\mathbf{H}$ through a $1\times1$ convolution, then applies global average pooling (GAP) and softmax to obtain normalized expert weights $\alpha_k$, $k\in\{1,2,3\}$. Although these weights are shared across all receiving grid positions within each map, the expert feature maps retain their spatial variation, allowing the fused features to vary across different grid positions. The weighted expert feature map $\mathbf{B}$ is projected back to the decoder width through a $1\times1$ convolution, yielding $\Delta\mathbf{H}$, which is then added to the output of the $3\times3$ convolution applied to $\mathbf{H}$ as an adaptive refinement. A separate $1\times1$ projection of $\mathbf{D}_1$ provides a spatial residual path that retains access to spatial features before angular conditioning. The refined convolutional features are then added to this spatial residual, followed by GELU activation and spatial dropout to obtain $\mathbf{F}$. Finally, a convolutional output head followed by sigmoid activation transforms $\mathbf{F}$ to the EMF map.

\vspace{-1\baselineskip}
\section{Problem formulation and decomposition}
\label{sec:proposed_framework}
With the trained OCRU-Net providing efficient E-field strength prediction for candidate BS configurations, this section first formulates the EMF-aware BS deployment problem. The resulting problem is then decomposed into an outer sequential decision problem solved by reinforcement learning to select BS positions and antenna orientations, and an inner power determination problem solved analytically.

\vspace{-1\baselineskip}
\subsection{EMF-aware BS Deployment Problem Formulation}
\label{subsec:problem}
Based on the EMF exposure assessment model introduced in Section~\ref{sec:signal_problem}, the optimization variables comprise the active BS set $\mathcal{B}_{\mathrm{a}}$ and the corresponding deployment configuration $\boldsymbol{\xi}=\{\boldsymbol{\xi}_b\mid b\in\mathcal{B}_{\mathrm{a}}\}$ with $\boldsymbol{\xi}_b = (\boldsymbol{\Phi}_{b}, p_{b,\max}^{\mathrm{req}})$, which specifies the positions, antenna orientations, and requested maximum transmit powers of the active BSs. Accordingly, the problem of minimizing the average EMF exposure experienced by the UEs across all dynamic scenarios based on \eqref{eq:scenario_emf_metrics} is formulated as
\begin{subequations}
\label{eq:optimization_problem}
\begin{align}
    \underset{
        \mathcal{B}_{\mathrm{a}},
        \,\boldsymbol{\xi}
    }{\operatorname{minimize}}
    \quad
    &
    \frac{1}{N_{\Omega}}
    \sum_{\omega\in\Omega}
    \bar{E}_{\omega}
    \left(
        \boldsymbol{\xi}
    \right)
    \label{eq:optimization_objective}
    \\
    \operatorname{subject~to}
    \quad
    &
    \mathbf{q}_b
    \in
    \mathcal{Q}_{\mathrm{dep}},
    \qquad
    \forall b\in\mathcal{B}_{\mathrm{a}},
    \label{eq:deployable_position_constraint}
    \\
    &
    \theta_b\in\boldsymbol{\Theta},
    \qquad
    \forall b\in\mathcal{B}_{\mathrm{a}},
    \label{eq:orientation_constraint}
    \\
    &
    p_{b,\max}^{\mathrm{req}}\leq P_{\max},
    \qquad
    \forall b\in\mathcal{B}_{\mathrm{a}},
    \label{eq:power_constraint}
    \\
    &
    C_\omega \geq C_{\mathrm{th}},
    \qquad
    \forall \omega\in\Omega.
    \label{eq:coverage_constraint}
\end{align}
\end{subequations}
The deployable position constraint \eqref{eq:deployable_position_constraint} restricts each BS position to the predefined candidate set $\mathcal{Q}_{\mathrm{dep}}$, which is constructed from the previously defined grid cell centers located on building rooftops, as shown in Fig.~\ref{fig:autobsdeploy}. The orientation constraint in \eqref{eq:orientation_constraint} requires the azimuth orientation of each BS antenna to be selected from the uniformly discretized set $\boldsymbol{\Theta}=\{\theta_o=2\pi o/N_{\mathrm{ori}}\mid o=0,1,\ldots,N_{\mathrm{ori}}-1\}$, where $N_{\mathrm{ori}}$ denotes the number of discrete antenna orientations. The power constraint \eqref{eq:power_constraint} limits the requested maximum transmit power of each active BS in \eqref{eq:PRF} by $P_{\max}$, while the coverage constraint \eqref{eq:coverage_constraint} enforces the coverage ratio in each dynamic scenario $C_\omega$ to be larger than the target threshold $C_{\mathrm{th}}$. At each trajectory sample $(\omega,k,t)$, the UE $k$ is considered covered when its SINR satisfies $\gamma_{\omega,k,t}\geq\gamma_{\mathrm{th}}$, thereby enforcing the minimum QoS requirement.

\subsection{Problem Decomposition}
\label{subsec:problem_decom}
Solving the optimization problem in \eqref{eq:optimization_problem} remains challenging for several reasons. Firstly, it requires the joint optimization of the number of active BSs, their positions, antenna orientations, and transmit powers. Directly incorporating all these deployment variables into a single learning action substantially enlarges the action space. Secondly, the deployment has to satisfy the coverage constraints in \eqref{eq:coverage_constraint} over all considered dynamic scenarios, requiring the policy to learn deployment decisions that are robust. Thirdly, the deployment policy should be applicable to different deployment regions and generalizable to unseen region, which introduces additional difficulties due to the variations in building geometries, BS candidate positions, and UE trajectories.

To address these difficulties, the proposed EMF-aware BS deployment framework decomposes the optimization problem in \eqref{eq:optimization_problem} into an outer sequential BS deployment process and an inner power determination process. The reinforcement learning agent operates only in the outer process, where it updates the BS deployment configuration $\boldsymbol{\Phi}=\{\boldsymbol{\Phi}_b\mid b\in\mathcal{B}_{\mathrm{a}}\}$ by changing the number of active BSs and adjusting their positions and antenna orientations. Once an outer configuration $\boldsymbol{\Phi}$ is given, the inner power determination process computes the transmit powers of all active BSs. Specifically, the inner power determination problem is formulated as
\begin{equation}
\label{eq:decomposed_problem}
\begin{aligned}
&\mathbf{p}^{\star}(\boldsymbol{\Phi})
=
\underset{\mathbf{p}}{\arg\min}
 \frac{1}{N_{\mathrm{sc}}}
\sum_{\omega\in\Omega}
\bar{E}_{\omega}(\boldsymbol{\Phi},\mathbf{p}) \\
&\text{subject to }
    \eqref{eq:power_constraint}
    \text{ and }
    \eqref{eq:coverage_constraint},
\end{aligned}
\end{equation}
where $\mathbf{p}=\{p_{b,\max}^{\mathrm{req}}|{b\in\mathcal{B}_{\mathrm{a}}}\}$ contains the transmit powers of all active BSs. For a given BS deployment configuration $\boldsymbol{\Phi}$, the average UE EMF exposure in \eqref{eq:decomposed_problem} increases monotonically with the actual transmit powers according to \eqref{eq:scaled_bs_e_field} and hence with the requested maximum transmit powers through the PRF relation in \eqref{eq:PRF}. Therefore, the inner power determination problem is equivalent to finding the lowest possible power that fulfills the constraints \eqref{eq:power_constraint} and \eqref{eq:coverage_constraint}. 

\subsection{Power Determination Algorithm}
Algorithm~\ref{alg:power_allocation_algo} summarizes the proposed power determination procedure with the main steps introduced below. The UE association of each trajectory sample $(\omega,k,t)$ is first determined using \eqref{eq:ue_association}, and the corresponding reference received power $P_{b^{\star},\omega,k,t}^{\mathrm{ref}}$ is evaluated at the reference $P_{\mathrm{ref}}$ according to \eqref{eq:shared_emf_and_received_power} in step 2. Since the coverage constraint in \eqref{eq:coverage_constraint} requires only a fraction $C_{\mathrm{th}}$ of the trajectory samples in each dynamic scenario to satisfy $\gamma_{\mathrm{th}}$, a retained sample set $\mathcal{R}_{\omega}$ is constructed for each scenario $\omega$ to identify the samples whose SINR requirements are explicitly enforced. During the construction of $\mathcal{R}_{\omega}$, inter-cell interference is temporarily neglected to decouple the SINR constraints associated with all the active BSs in \eqref{eq:ue_sinr}. Under this assumption, the transmit power required by each trajectory sample $(\omega,k,t)$ is calculated in step 4 as
\begin{equation}
p_{\omega,k,t}
=
\frac{
P_{\mathrm{ref}}P_{\mathrm{N}}\gamma_{\mathrm{th}}
}{
P_{b^{\star},\omega,k,t}^{\mathrm{ref}}
}.
\label{eq:initial_required_power}
\end{equation}
For each scenario $\omega$, its $K_\omega T$ trajectory samples are sorted in ascending order of $p_{\omega,k,t}$ in step 5. The first $M_\omega=\left\lceil C_{\mathrm{th}}K_\omega T\right\rceil$ samples requiring the lowest transmit powers are retained to form $\mathcal{R}_{\omega}$ in step 6. Enforcing $\gamma_{\omega,k,t}\geq\gamma_{\mathrm{th}}$ for every sample in $\mathcal{R}_{\omega}$ ensures that at least $C_{\mathrm{th}}$ percentage of the trajectory samples is covered in scenario $\omega$. Therefore, the initial transmit power of active BS $b$ is obtained in step 7 as
\begin{equation}
p_{b,\omega}^{(0)}
=
\max_{\substack{
(\omega,k,t)\in\mathcal{R}_{\omega}\\
b_{\omega,k,t}^{\star}=b
}}
p_{\omega,k,t}, \quad
b\in\mathcal{B}_{\mathrm{a}}.
\label{eq:initial_bs_power}
\end{equation}
Then, the inter-cell interference is reintroduced, and at iteration $i$, the power vector
$\mathbf{p}_{\omega}^{(i)}=\left\{p_{b,\omega}^{(i)}\mid b\in\mathcal{B}_{\mathrm{a}}\right\}$
is refined by recalculating the SINR $\gamma_{\omega,k,t}^{(i)}$ of each retained sample in step 9 and updating the transmit power of every active BS in step 10 according to
\begin{equation}
p_{b,\omega}^{(i+1)}
=
\max_{\substack{
(\omega,k,t)\in\mathcal{R}_{\omega}\\
b_{\omega,k,t}^{\star}=b
}}
\frac{
p_{b,\omega}^{(i)}\gamma_{\mathrm{th}}
}{
\gamma_{\omega,k,t}^{(i)}
},
\quad
b\in\mathcal{B}_{\mathrm{a}}.
\label{eq:fixed_point_power_update}
\end{equation}
The iteration for scenario $\omega$ continues until the maximum variation between two successive power vectors falls below the predefined convergence tolerance $\epsilon_{\mathrm{p}}$ in step 11. Upon convergence, the resulting transmit power vector is denoted by
$\mathbf{p}_{\omega}^{\text{act}}=\left\{p_{b,\omega}^{\text{act}}\mid b\in\mathcal{B}_{\mathrm{a}}\right\}$ in step 12. The UE number dependent PRF is then obtained for each active BS from $\bar{L}_{b,\omega}$ calculated in step 3, and the corresponding requested maximum transmit power is calculated in step 18 as
\begin{equation}
p_{b,\omega,\max}^{\text{req}}
=
\frac{
p_{b,\omega}^{\text{act}}
}{
\alpha_{\text{PRF}}(\bar{L}_{b,\omega})
}.
\label{eq:scenario_requested_power}
\end{equation}
After all dynamic scenarios have been evaluated, the largest requested power is retained for each active BS because a single maximum transmit power must be provisioned across all scenarios in step 23.
However, the deployment is declared infeasible if the iteration fails to converge within $I_{\max}$ iterations for any scenario in step 15, or if the power constraint is violated in step 20 for any active BS. In addition, the coverage constraint in \eqref{eq:coverage_constraint} is explicitly verified for every dynamic scenario because some deployment configurations $\boldsymbol{\Phi}$ may be unable to achieve the target coverage ratio even within the allowable transmit power range in step 27. Otherwise, $\mathbf{p}^{\star}(\boldsymbol{\Phi})$ is returned as the requested maximum transmit power vector for the considered deployment in step 29.

\begin{algorithm}[t]
\caption{Power Determination Algorithm}
\label{alg:power_allocation_algo}
\begin{algorithmic}[1]
\REQUIRE $\boldsymbol{\Phi}$, $\Omega$, $C_{\mathrm{th}}$,
$\gamma_{\mathrm{th}}$, $P_{\max}$, $\epsilon_{\mathrm{p}}$, $I_{\max}$

\FOR{$\omega\in\Omega$}
    \STATE Determine $b_{\omega,k,t}^{\star}$ and $P_{b^{\star},\omega,k,t}^{\mathrm{ref}}$
    using \eqref{eq:ue_association} and \eqref{eq:shared_emf_and_received_power}

    \STATE Compute $\bar{L}_{b,\omega}$ for all $b\in\mathcal{B}_{\mathrm{a}}$ 
    
    \STATE Compute $p_{\omega,k,t}$ using \eqref{eq:initial_required_power}

    \STATE Sort the sample indices $(k,t)$ of $p_{\omega,k,t}$ ascendingly

    \STATE Add the first $\left\lceil C_{\mathrm{th}}K_{\omega}T\right\rceil$ sample indices to $\mathcal{R}_{\omega}$

    \STATE Initialize $\mathbf{p}_{\omega}^{(0)}$ using \eqref{eq:initial_bs_power}

    \FOR{$i=0,1,\ldots,I_{\max}-1$}
        \STATE Evaluate $\gamma_{\omega,k,t}^{(i)}$ for all $(k,t)\in\mathcal{R}_{\omega}$ using \eqref{eq:ue_sinr}
        \STATE Update $p_{b,\omega}^{(i+1)}$ for all $ b\in\mathcal{B}_{\mathrm{a}}$ using \eqref{eq:fixed_point_power_update}

        \IF{$\left\|\mathbf{p}_{\omega}^{(i+1)}-\mathbf{p}_{\omega}^{(i)}\right\|\leq\epsilon_{\mathrm{p}}$}
            \STATE Set $p_{b,\omega}^{\text{act}} = p_{b,\omega}^{(i+1)}$ and put $p_{b,\omega}^{\text{act}}$ into $\mathbf{p}_{\omega}^{\mathrm{act}}$
            \STATE \textbf{break}
        \ELSIF{$i=I_{\max}-1$}
            \STATE \textbf{return} infeasible
        \ENDIF
    \ENDFOR

    \STATE Compute $p_{b,\omega,\max}^{\mathrm{req}}$ using \eqref{eq:scenario_requested_power}

    \IF{$\exists\,b\in\mathcal{B}_{\mathrm{a}}$ such that $p_{b,\omega,\max}^{\mathrm{req}}>P_{\max}$}
        \STATE \textbf{return} infeasible
    \ENDIF
\ENDFOR

\STATE Set $p_{b,\max}^{\mathrm{req}}
= \max_{\omega\in\Omega} p_{b,\omega,\max}^{\mathrm{req}}, \forall b\in\mathcal{B}_{\mathrm{a}}$
\STATE Set $\mathbf{p}^{\star}
= \left\{ p_{b,\max}^{\mathrm{req}} \mid b\in\mathcal{B}_{\mathrm{a}} \right\}$

\STATE Evaluate $C_{\omega}$ using $\mathbf{p}^{\star}$
\IF{$C_{\omega}<C_{\mathrm{th}}$}
    \STATE \textbf{return} infeasible
\ELSE
    \STATE \textbf{return} $\mathbf{p}^{\star}(\boldsymbol{\Phi})$
\ENDIF
\ENSURE $\mathbf{p}^{\star}(\boldsymbol{\Phi})$ or infeasible
\end{algorithmic}
\end{algorithm}

With $\mathbf{p}^{\star}(\boldsymbol{\Phi})$ determined, the problem in \eqref{eq:optimization_problem} is transformed into a problem that optimize the active BS set with their positions and orientations, expressed as
\begin{subequations}
\label{eq:reformulated_outer_problem}
\begin{align}
    \underset{
        \mathcal{B}_{\mathrm{a}},
            \boldsymbol{\Phi}
    }{\operatorname{minimize}}
    \quad
    & 
    \bar{E}(\boldsymbol{\Phi}) = \frac{1}{N_{\mathrm{sc}}}
    \sum_{\omega\in\Omega}
    \bar{E}_{\omega}
    \left(
        \boldsymbol{\Phi},
        \mathbf{p}^{\star}
        \left(
            \boldsymbol{\Phi}
        \right)
    \right)
    \\
    \operatorname{subject~to}
    \quad
    & 
    \eqref{eq:deployable_position_constraint},
    \eqref{eq:orientation_constraint},
    \eqref{eq:power_constraint}, \text{and}
    \eqref{eq:coverage_constraint},
\end{align}
\end{subequations}
where $\bar{E}(\boldsymbol{\Phi})$ is the EMF exposure averaged over all scenarios. It should be noted that the constraints \eqref{eq:power_constraint} and \eqref{eq:coverage_constraint} still need to be retained in \eqref{eq:reformulated_outer_problem}, since $\boldsymbol{\Phi}$ might be infeasible at output of Algorithm~\ref{alg:power_allocation_algo}. 

\section{Transferable BS Deployment Policy Learning}
\label{sec:policy_general}
Based on the simplified problem in \eqref{eq:reformulated_outer_problem}, this section formulates the outer sequential BS deployment process as a Markov decision process (MDP). The architecture of the proposed framework and the training procedure for the EMF-aware deployment agent are then presented.

\subsection{MDP Formulation}
\label{subsec:mdp_power}

The outer sequential BS deployment process is formulated as a MDP with $\mathcal{M}=(\mathcal{S},\mathcal{A},\mathcal{P},\mathcal{R},\gamma)$ \cite{sutton1998reinforcement}, where $\mathcal{S}$ and $\mathcal{A}$ are the state and action spaces, $\mathcal{P}$ represents the state transition probability $\mathcal{P}(\mathbf{s}_{\tau+1}\mid\mathbf{s}_{\tau}, a_{\tau})$ induced by a deployment modification $a_{\tau}$ at state $\mathbf{s}_{\tau}$, $\mathcal{R}$ defines the reward function, and $\gamma\in[0,1]$ is the discount factor. Each episode contains at most $N_{\text{st}}$ deployment steps, indexed by $\tau\in\{0,1,\ldots,N_{\text{st}}-1\}$, during which the agent iteratively modifies the BS configurations and searches for a deployment that fulfills all the constraints with minimal EMF exposure. In this section, the detailed design of each component of MDP is introduced.

\subsubsection{State Design}
The state $\mathbf{s}_{\tau}\in\mathcal{S}$ describes the current deployment status after applying the power determination algorithm~\ref{alg:power_allocation_algo}, which contains the map based states, the candidate feature states, and a normalized step index, as illustrated in Fig.~\ref{fig:AC_structure}. The map based states includes the normalized building height map of the current deployment region, the EMF and coverage map under $\mathbf{p}^{\star}(\boldsymbol{\Phi})$. Additionally, each candidate BS is represented by features that consist of its normalized position, activation status, antenna orientation if active, and local performance including the mean EMF exposure and coverage value within a small neighborhood around the candidate position. Finally, the normalized step index serves as a scalar state component to indicate the progress of the sequential deployment process within an episode. These state components are encoded for the policy network according to their different forms, as described later in Section \ref{subsec:candidate_wise_policy} and shown in Fig.~\ref{fig:PPO_AC}.

\subsubsection{Action Design}
The BS deployment at $\tau$-th step is represented by the binary layout matrix $\mathbf{Z}_{\tau}=[z_{b,o}^{\tau}]\in\{0,1\}^{Q_{\mathrm{dep}}\times N_{\mathrm{ori}}}$, where $z_{b,o}^{\tau}=1$ denotes that candidate position $\mathbf{q}_b\in\mathcal{Q}_{\mathrm{dep}}$ with $o$-th antenna orientation is active, and otherwise it is inactive. At each step, given $\mathbf{s}_{\tau}$, the agent selects an action $a_{\tau}\in\mathcal{A}_{\tau}$ according to the policy $\pi(a_{\tau}\mid\mathbf{s}_{\tau})$, which represents the probability of selecting action $a_{\tau}$ at state $\mathbf{s}_{\tau}$. The action is defined as $a_{\tau}=(b_{\tau},o_{\tau},\delta_{\tau})$, where $(b_{\tau},o_{\tau})$ identifies the BS position and antenna orientation to be modified, while $\delta_{\tau}\in\{0,1\}$ denotes the corresponding toggle operation, with $\delta_{\tau}=1$ representing activation and $\delta_{\tau}=0$ representing deactivation as shown in Fig.~\ref{fig:autobsdeploy}. The valid action set $\mathcal{A}_{\tau}$ is restricted based on the current layout $\mathbf{Z}_{\tau}$, allowing $\delta_{\tau}=1$ only at inactive $(b_{\tau},o_{\tau})$ and $\delta_{\tau}=0$ only for currently active $(b_{\tau},o_{\tau})$. After action $a_{\tau}$ is applied, the layout is updated from $\mathbf{Z}_{\tau}$ to $\mathbf{Z}_{\tau+1}$, and the agent observes the next state $\mathbf{s}_{\tau+1}$.

\subsubsection{Reward Design}
The reward is defined to align the sequential deployment process with the objective in \eqref{eq:reformulated_outer_problem}, minimizing the EMF exposure averaged over all dynamic scenarios. At each step $\tau$, the score of the current layout $\mathbf{Z}_{\tau}$ is defined as
\begin{equation}
    J_{\tau} = f(\bar{E}_{\tau})-w_{\mathrm{C}}\max( 
        C_{\mathrm{th}}-C_{\tau},0),
    \label{eq:layout_score}
\end{equation}
where $w_{\mathrm{C}}$ is the penalty factor for coverage constraint, $C_{\tau}=\min_{\omega\in\Omega}C_{\omega,\tau}$ denotes the lowest coverage ratio among all scenarios. Specifically, $f(\bar{E}_{\tau})$ computes the EMF exposure score
\begin{equation}
\begin{aligned}
    f(\bar{E}_{\tau})
    =&-w_0\bar{E}_{\tau}
    + w_{1}\log\left(\frac{E_0+\epsilon_{\mathrm{E}}}{\bar{E}_{\tau}+\epsilon_{\mathrm{E}}}\right)
    \\
    &+
    \chi_{\tau}
    \left[
        w_2\max (E_1-\bar{E}_\tau,0)
        +
        w_3\max (E_2-\bar{E}_\tau,0)
    \right].
\end{aligned}
\label{eq:emf_score}
\end{equation}
The first term considers the averaged EMF exposure directly, and the logarithmic term provides a smooth shaping reward that encourages the policy to reduce the EMF exposure below this intermediate low exposure reference $E_0$. The last two hinge terms use $E_1$ and $E_2$ as progressively stricter low-exposure milestones, where $E_2<E_1<E_0$. Both terms are multiplied by the feasibility indicator $\chi_{\tau}\in\{0,1\}$, so the additional bonuses are awarded only when $\mathbf{Z}_{\tau}$ is deemed feasible by Algorithm~\ref{alg:power_allocation_algo}, thereby guiding the policy toward progressively lower exposure levels. These thresholds are predefined according to the expected low exposure range and are kept fixed during training and evaluation.

However, using only a terminal reward such as \eqref{eq:layout_score} at the end of an episode leads to a sparse reward and difficulties in credit assignment, since the agent receives little feedback on whether each intermediate deployment modification improves or degrades the objective. Therefore, a score difference step reward is used as the immediate reward of action $a_{\tau}$
\begin{equation}
    r_{\tau}=J_{\tau+1}-J_{\tau},\quad \tau=0,\ldots,N_{\text{st}}-2.
    \label{eq:score_difference_reward}
\end{equation}
At the final deployment step $N_{\text{st}}-1$, the reward is formulated using the best score encountered during the episode
\begin{equation}
    r_{N_{\text{st}}-1}=J_{\max}-J_{N_{\text{st}}-1},
    \label{eq:best_state_terminal_reward}
\end{equation}
where $J_{\max}=\max_{0\leq \tau\leq N_{\text{st}}-1}J_{\tau}$. 
The terminal reward differs from the previous ones in \eqref{eq:score_difference_reward} because the sequential deployment policy is used to search for low exposure layouts throughout the episode, while the performance of the terminal layout itself is not of primary interest. During exploration, activation and deactivation actions may temporarily reduce the deployment score while allowing the agent to search for potentially better layouts. Therefore, the best score encountered throughout the episode is retained and used to define the terminal reward. Combining \eqref{eq:score_difference_reward} and \eqref{eq:best_state_terminal_reward}, the discounted return from deployment step $\tau$ is
\begin{equation}
\begin{aligned}
    G_{\tau}
    &=
    \sum_{m=\tau}^{N_{\text{st}}-1}
    \gamma^{m-\tau}r_m
    \\
    &=
    \sum_{m=\tau}^{N_{\text{st}}-2}
    \gamma^{m-\tau}
    \left(
        J_{m+1}-J_m
    \right)
    +
    \gamma^{N_{\text{st}}-1-\tau}
    \left(
        J_{\max}-J_{N_{\text{st}}-1}
    \right).
\end{aligned}
\label{eq:step_return}
\end{equation}
It can be observed that when $\gamma$ is close to one, \eqref{eq:step_return} approximates the improvement of the best deployment found during the episode over the deployment at step $\tau$. Overall, this reward design provides dense step-wise feedback while preserving alignment with the objective of discovering low exposure layouts.
\subsection{Network Architecture with Scoring Actor}
\label{subsec:candidate_wise_policy}

\begin{figure*}[!t]
\centering
\includegraphics[width=6in]{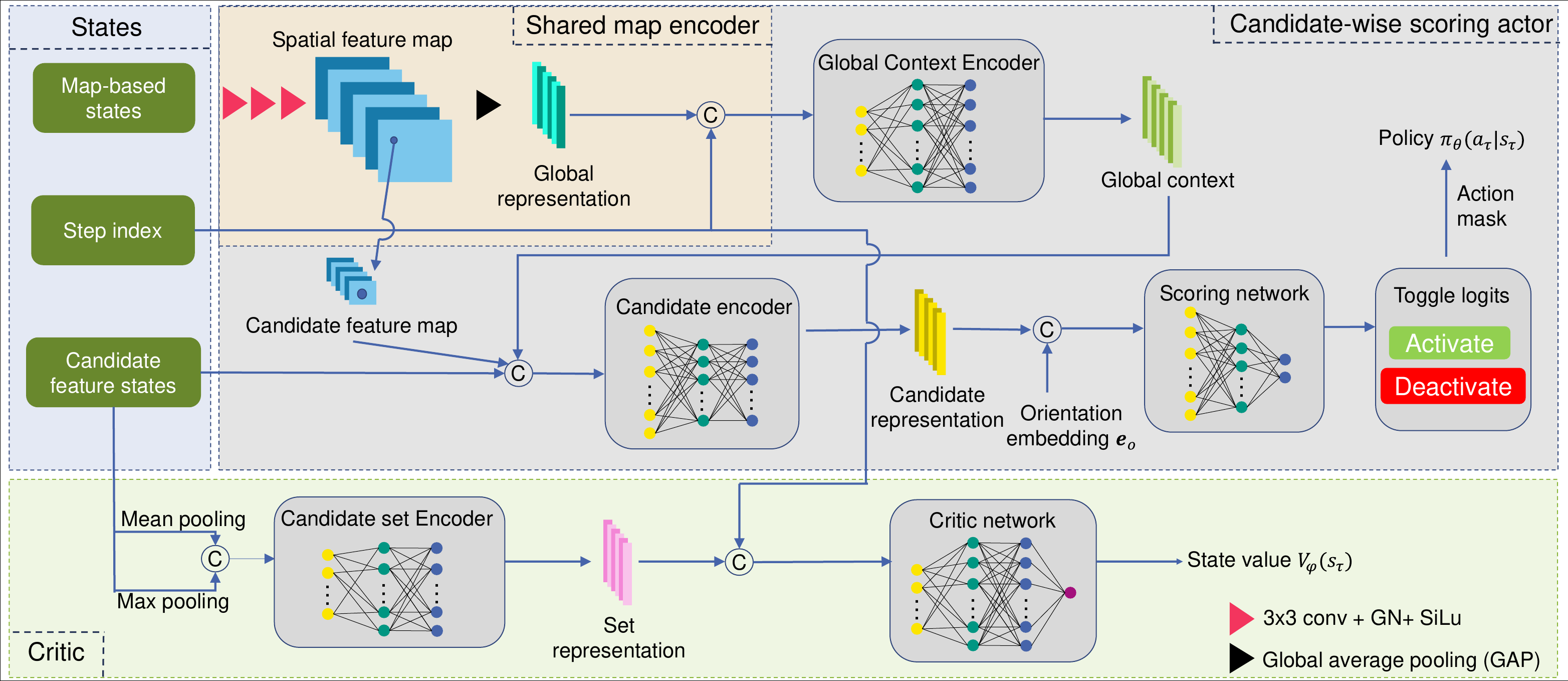}
\caption{Actor-critic network structure with candidate-wise scoring actor.}
\label{fig:AC_structure}
\end{figure*}

The EMF-aware deployment framework employs the actor-critic architecture illustrated in Fig.~\ref{fig:AC_structure}, where the actor selects an action based on the current state, while the critic estimates the expected return of that state. To learn a deployment strategy that can be transferred across deployment regions rather than a set of region-specific action preferences, the policy should not rely on fixed candidate index dependent action as in \cite{lee2025autobs} because candidate indices do not have consistent spatial meanings across different regions. Instead, the policy should evaluate each candidate according to its current activation status and the overall EMF exposure and coverage conditions. Accordingly, the actor is designed as a candidate-wise scoring network whose encoders and actor parameters are shared across all candidates. The network architectures of the candidate-wise scoring actor and the critic are presented as follows.

The map-based states are first processed by a convolutional encoder to obtain a spatial feature map, from which a global representation is extracted through GAP and combined with the normalized deployment step index to form the global deployment context. In addition, the local spatial feature is retained and sampled at the candidate position, after which the shared candidate encoder combines this candidate spatial feature, the corresponding candidate feature states, and the global context to produce a candidate representation. The resulting candidate representation is further combined with the periodic orientation embedding $\mathbf{e}_{o}=[\cos\theta_o,\sin\theta_o]$, and processed by the shared scoring network to obtain the activation and deactivation logits, which are used to calculate policy in \eqref{eq:masked_policy}. The mask induced by the valid action set $\mathcal{A}_{\tau}$ defined in Section~\ref{subsec:mdp_power} is then applied, ensuring that the resulting policy assigns zero probability to all invalid actions. Unlike the actor, which retains candidate specific representation, the critic reuses the encoded state information but aggregates the candidate information at the set level because it evaluates the deployment state as a whole. Specifically, the features of valid candidates are summarized by permutation-invariant mean and maximum pooling to obtain a set representation, which is then combined with the global deployment context and passed through the critic network to estimate the expected return from the current state, defined as state value in \eqref{eq:critic_value}. In this way, this design enables a single actor-critic model to handle deployment regions with different candidate numbers and spatial configurations of candidates.

\subsection{PPO-based Actor-Critic with Elite Behavior Cloning}
\label{subsec:ac_ppo_deployment}

\begin{figure}[!t]
\centering
\includegraphics[width=3.5in]{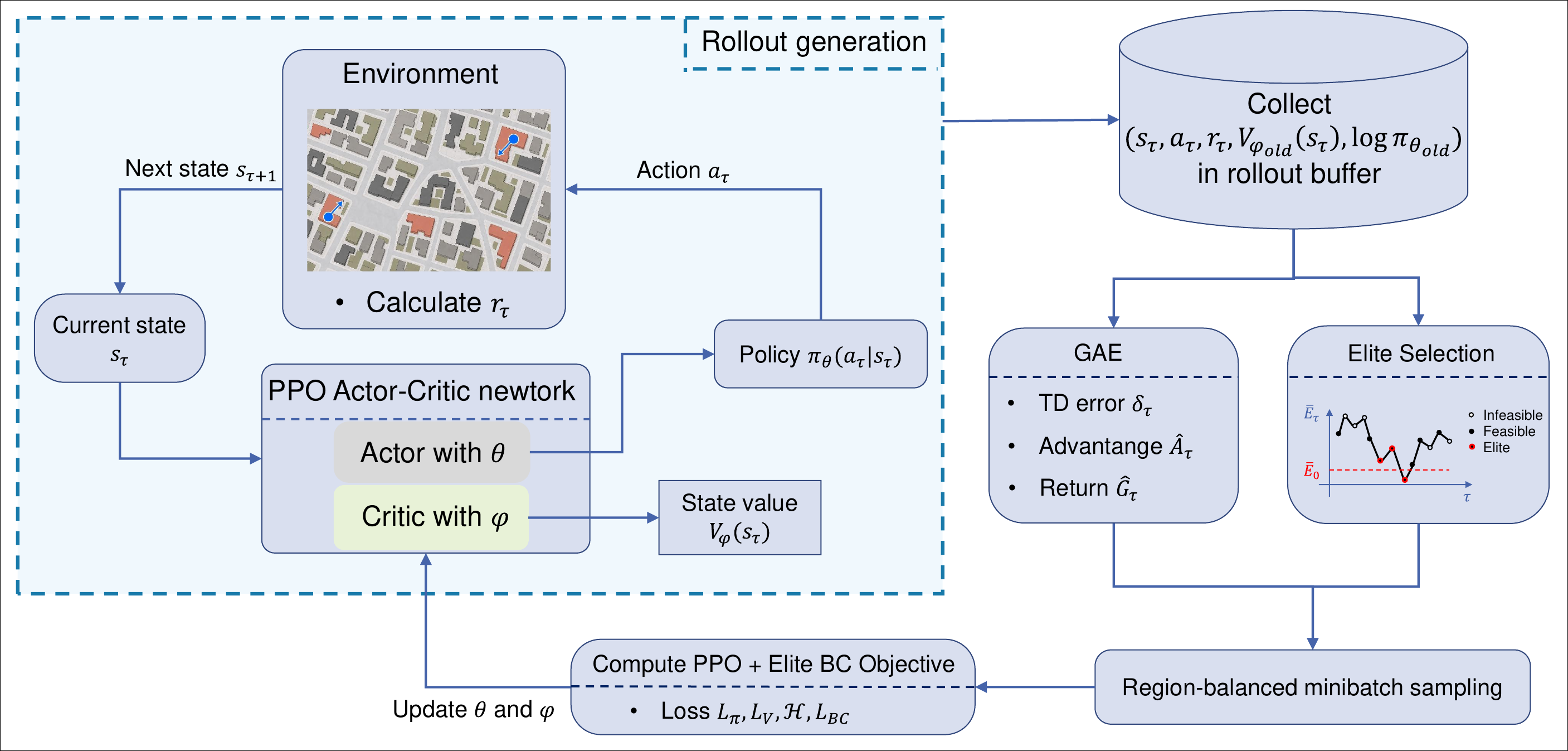}
\caption{PPO training procedure illustration.}
\label{fig:PPO_AC}
\end{figure}
With the actor-critic architecture introduced above, the EMF-aware deployment framework is trained with PPO through iterative rollout collection and parameter updates, as illustrated in  in Fig.~\ref{fig:PPO_AC}. During rollout generation, the actor parameterized by $\theta$ receives the current state $\mathbf{s}_{\tau}$ and produces the action logits as mentioned in Section~\ref{subsec:mdp_power}. Then, the layout dependent action mask is applied to these logits, restricting the policy $\pi_{\theta}$ to the valid actions in $\mathcal{A}_{\tau}$
\begin{equation}
    \pi_{\theta}(a\mid\mathbf{s}_{\tau})
    =
    \frac{
        \exp\left(l_{\theta}(a,\mathbf{s}_{\tau})\right)
    }{
        \sum_{a'\in\mathcal{A}_{\tau}}
        \exp\left(l_{\theta}(a',\mathbf{s}_{\tau})\right)
    },
    \quad
    a\in\mathcal{A}_{\tau},
    \label{eq:masked_policy}
\end{equation}
Afterwards, an action $a_{\tau}$ is sampled according to the policy $\pi_{\theta}(\cdot\mid\mathbf{s}_{\tau})$. Meanwhile, the critic parameterized by $\psi$ evaluates the $\mathbf{s}_{\tau}$ and approximates the expected discounted return defined in \eqref{eq:step_return} as
\begin{equation}
    V_{\psi}(\mathbf{s}_{\tau})\approx \mathbb{E}_{\pi_{\theta}}\left[G_{\tau}\mid\mathbf{s}_{\tau}\right].
    \label{eq:critic_value}
\end{equation}
The sampled action is subsequently executed in the environment, which evaluates the resulting BS deployment, returns the immediate reward $r_{\tau}$ defined in \eqref{eq:score_difference_reward}, and transitions to the next state $\mathbf{s}_{\tau+1}$ as shown in Fig.~\ref{fig:PPO_AC}. At each deployment step under the current policy $\pi_{\theta_{\mathrm{old}}}$, the state $\mathbf{s}_{\tau}$, action $a_{\tau}$, reward $r_{\tau}$, estimated state value $V_{\psi_{\mathrm{old}}}(\mathbf{s}_{\tau})$, log-probability $\pi_{\theta_{\mathrm{old}}}(a_{\tau}\mid\mathbf{s}_{\tau})$ and next state $\mathbf{s}_{\tau+1}$, are stored in the rollout buffer. Here, the $\psi_{\text{old}}$ and $\theta_{\text{old}}$ are denoted by old since they have not yet been updated. 

Once sufficient rollout data have been collected, PPO proceeds to the parameter update stage, where the actor parameters $\theta$ and critic parameters $\psi$ are optimized. The collected rollout data are used to compute the temporal difference (TD) residuals
\begin{equation}
    \delta_{\tau} = r_{\tau} +\gamma V_{\psi_{\mathrm{old}}}(\mathbf{s}_{\tau+1}) -V_{\psi_{\mathrm{old}}}(\mathbf{s}_{\tau}),
    \label{eq:td_residual}
\end{equation}
and the generalized advantage estimate is given by
\begin{equation}
    \hat{A}_{\tau} =\sum_{m=0}^{N_{\text{st}}-\tau-1}(\gamma\lambda_{\text{GAE}})^{m}\delta_{\tau+m},
    \label{eq:gae_advantage}
\end{equation}
where $\lambda_{\text{GAE}}$ controls the bias and variance trade-off in advantage estimation \cite{sutton1998reinforcement}. The corresponding value target is
\begin{equation}
    \hat{G}_{\tau}
    =
    \hat{A}_{\tau}
    +
    V_{\psi_{\mathrm{old}}}(\mathbf{s}_{\tau}),
    \label{eq:gae_value_target}
\end{equation}
where $\hat{G}_{\tau}$ denotes the estimated return target computed from the rollout. The critic is trained by minimizing the squared error between the predicted value and $\hat{G}_{\tau}$ in \eqref{eq:gae_value_target}
\begin{equation}
    \mathcal{L}_{V}(\psi)
    =
    \mathbb{E}_{\tau}
    \left[
        \left(
            V_{\psi}(\mathbf{s}_{\tau})
            -
            \hat{G}_{\tau}
        \right)^2
    \right].
    \label{eq:value_loss}
\end{equation}
The actor is updated by maximizing the PPO clipped surrogate objective, which is constructed using the probability ratio between the updated policy and the rollout policy
\begin{equation}
    \rho_{\tau}(\theta)
    =
    \frac{
        \pi_{\theta}(a_{\tau}\mid\mathbf{s}_{\tau})
    }{
        \pi_{\theta_{\mathrm{old}}}(a_{\tau}\mid\mathbf{s}_{\tau})
    },
    \label{eq:ppo_ratio}
\end{equation}
and the policy objective is written as \cite{schulman2017proximalpolicyoptimizationalgorithms}
\begin{equation}
    \mathcal{L}_{\pi}(\theta)
    =
    \mathbb{E}_{\tau}
    \left[
        \min
        \left(
            \rho_{\tau}(\theta)\hat{A}_{\tau},
            \operatorname{clip}
            \left(
                \rho_{\tau}(\theta),
                1-\epsilon_{\mathrm{c}},
                1+\epsilon_{\mathrm{c}}
            \right)
            \hat{A}_{\tau}
        \right)
    \right],
    \label{eq:ppo_policy_objective}
\end{equation}
where $\epsilon_{\mathrm{c}}$ limits the extent of the policy update and prevents excessively large changes in the deployment policy after one batch of rollout data, thereby improving training stability.

In addition to the PPO policy objective in \eqref{eq:ppo_policy_objective}, an auxiliary elite BC term is introduced because feasible low exposure deployments are rarely encountered during exploration and their action sequences are discarded after on-policy updates. Inspired by self-imitation learning \cite{oh2018selfimitationlearning} and the auxiliary imitation objective of demonstration augmented policy gradient (DAPG) \cite{rajeswaran2018learningcomplexdexterousmanipulation}, elite BC retains these high-quality action sequences and reinforces their actions through supervised imitation, thereby increasing the probability of reproducing and further exploring promising deployments. The trajectory segments rather than isolated actions are retained because such layouts typically result from a sequence of deployment modifications over successive steps. Specifically, an improvement step is first identified whenever the resulting layout is feasible and its average EMF exposure is lower than the best feasible value previously observed. An improvement step is selected as an elite endpoint if its exposure further satisfies $\bar{E}_\tau\leq E_1$ and the corresponding elite segment $\mathcal{T}_{\mathrm{elite}}$ extends from the immediately preceding improvement step to this elite endpoint as depicted in Fig.~\ref{fig:PPO_AC}. The elite BC loss is defined as
\begin{equation}
    \mathcal{L}_{\mathrm{BC}}(\theta)
    =
    -
    \frac{
        \sum_{\tau\in\mathcal{T}_{\mathrm{elite}}}
        \alpha_{\tau}
        \log
        \pi_{\theta}
        \left(
            a_{\tau}\mid\mathbf{s}_{\tau}
        \right)
    }{
        \sum_{\tau\in\mathcal{T}_{\mathrm{elite}}}
        \alpha_{\tau}
    },
    \label{eq:elite_bc_loss}
\end{equation}
where $\alpha_{\tau}$ is the weight assigned to the elite sample at step $\tau$. This loss increases the probability of actions that appear in low exposure deployment trajectories and acts only as an actor side regularization term, without modifying the value learning target. Therefore, the complete training loss minimized by the EMF-aware deployment framework is then written as
\begin{equation}
\begin{aligned}
    \mathcal{L}(\theta,\psi)
    =
    &-
    \mathcal{L}_{\pi}(\theta)
    +
    c_{V}\mathcal{L}_{V}(\psi)
    \\
    &-
    c_{\mathcal{H}}
    \mathbb{E}_{\tau}
    \left[
        \mathcal{H}
        \left(
            \pi_{\theta}(\cdot\mid\mathbf{s}_{\tau})
        \right)
    \right]
    +
    c_{\mathrm{BC}}\mathcal{L}_{\mathrm{BC}}(\theta).
\end{aligned}
\label{eq:ppo_total_loss}
\end{equation}
where $c_{V}$, $c_{\mathcal{H}}$, and $c_{\mathrm{BC}}$ denote the value loss, entropy loss, and elite BC coefficients, respectively. The first term maximizes the clipped PPO surrogate objective in \eqref{eq:ppo_policy_objective}, the second term trains the critic in \eqref{eq:value_loss}, the third term encourages exploration by increasing policy entropy calculated by $\mathcal{H}\left(\pi_{\theta}(\cdot\mid\mathbf{s}_{\tau})\right)$, and the last term biases the actor toward the actions that will generate low exposure deployment in \eqref{eq:elite_bc_loss}. Since PPO is an on-policy method, rollout data are collected using the current deployment policy and reused only for the current epochs. The elite BC term is therefore applied to elite segments extracted from the same rollout data, so that it regularizes the current PPO update without introducing an additional off-policy replay buffer.

When training a single shared policy over multiple deployment regions, the learning process should be controlled to prevent the policy from overfitting to regions that more frequently generate low exposure feasible layouts or are easier to optimize. Specifically, rollout samples are grouped by their source regions, and each minibatch contains an equal number of samples from every region. The policy, value, and entropy terms are averaged first within each region and then across regions, thereby giving all regions comparable influence on the shared actor-critic update and improving generalization ability. Additionally, the elite trajectory segments used in \eqref{eq:elite_bc_loss} are balanced across the training regions to prevent regions that generate more elite samples from dominating the actor side BC update. Within each PPO update, the number of retained elite segments is aligned to the smallest number among all the training regions and for regions containing additional segments, the retained subset is sampled randomly to preserve trajectory diversity.

\section{Numerical Results}
\label{sec:numerical_res}
This section presents the simulation and training settings, followed by the numerical results. The proposed methods are compared against representative baselines to evaluate the prediction performance of the OCRU-Net and the generalization capability of the modified PPO-based actor-critic BS deployment algorithm.

\subsection{OCRU-Net Settings and Results}
\subsubsection{Parameter Settings}
\begin{table}[!t]
\centering
\caption{OCRU-Net Training and architectural settings.}
\label{tab:surrogate_nn_settings}
\begin{tabular}{|l|c|l|c|}
\hline
Parameter & Value & Parameter & Value \\
\hline
$f_c$ & \SI{3.5}{GHz} &
$N_{\mathrm{tx,h}},N_{\mathrm{tx,v}}$ & $8,8$ \\
\hline
$z_b$ & \SI{30}{m} &
$z_g$ & \SI{1.5}{m} \\
\hline
Dropout rate & $0.06387$ &
No. of experts & $3$ \\
\hline
Batch size & $24$ &
Initial learning rate & $2.43\times10^{-4}$ \\
\hline
Weight decay & $3.54\times10^{-7}$ &
Optimizer & AdamW \\
\hline
\end{tabular}
\end{table}

The simulation and training settings for OCRU-Net are summarized in Table~\ref{tab:surrogate_nn_settings}. The dataset comprises 2,000 samples corresponding to different BS positions and antenna orientations, where 20\% of the samples are reserved for testing, and 70\% for training and the remaining 10\% for validation. The ground truth E-field values are transformed using $\log(1+E_b^{\mathrm{ref}})$ and subsequently normalized using the minimum and maximum transformed values of the training set. The OCRU-Net is trained from random initialization using AdamW to minimize the mean squared error (MSE) between the predicted and ground truth normalized E-field maps, averaged over all grid points and samples in each mini-batch. The learning rate follows a cosine decay schedule with a minimum value equal to 5\% of the initial learning rate. Training runs for up to 1,500 epochs with an early stopping patience of 200 epochs. The number of experts is selected empirically based on validation performance, where 3 experts achieved the lowest validation MSE and were therefore adopted in Fig.~\ref{fig:pa_unet_a}.

\subsubsection{Prediction Performance}
\begin{figure*}[!t]
\centering
\includegraphics[width=6in]{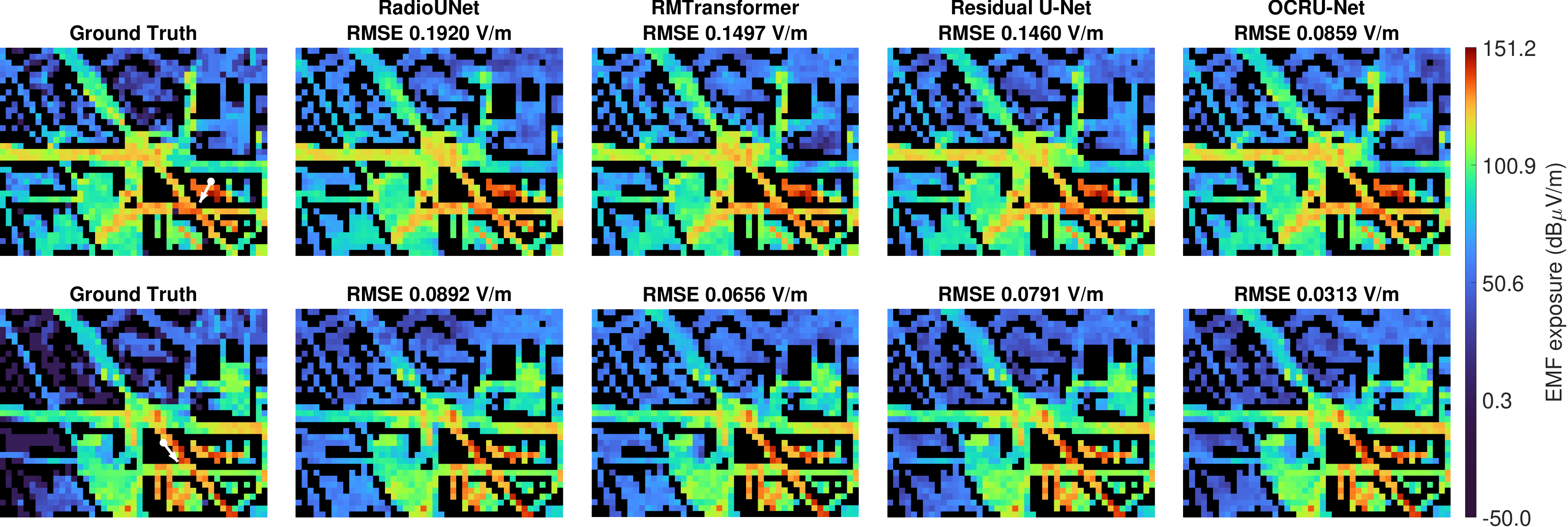}
\caption{Ground truth and predicted EMF exposure maps for two
test samples with different BS positions and antenna orientations. The RMSE reported for each prediction is calculated over the
corresponding map in \SI{}{V/m}.}
\label{fig:nn_comparison_results}
\end{figure*}

The prediction results are summarized in Table~\ref{tab:nn_ablation_results}. The normalized EMF root mean squared error (RMSE) measures the prediction error the prediction error in the normalized scale, whereas the original scale EMF RMSE is calculated after transforming the predictions back to \SI{}{V/m}. Both metrics are calculated for individual test maps and subsequently averaged across the test set. The proposed OCRU-Net achieves the lowest prediction errors among the considered schemes, with a normalized EMF RMSE of $0.00558$ and an original scale EMF RMSE of \SI{0.05389}{V/m}. Figure~\ref{fig:nn_comparison_results} presents two examples, with the ground truth maps shown in the leftmost column and the predictions from different NN schemes in the remaining columns. The white circle indicates the BS position, and the attached arrow denotes its antenna orientation. Since the reference transmit power $P_{\mathrm{ref}}$ is set to \SI{1}{\watt}, the resulting E-field maps are displayed in \SI{}{\decibel\micro V/m} using a common color scale to improve the visibility of the spatial variations. The OCRU-Net more accurately reproduces the ground truth EMF distributions in these examples, including the stronger E-field regions in the forward antenna direction along open streets and the weaker regions behind the antenna, achieving RMSE values of \SI{0.0859}{V/m} and \SI{0.0313}{V/m} for the two examples, respectively.

\begin{table}[t]
\centering
\caption{Comparison of EMF map prediction performance.}
\label{tab:nn_ablation_results}
\begin{tabular}{|c|c|c|}
\hline
NN Scheme &
Normalized EMF RMSE &
EMF RMSE (\si{V/m}) \\
\hline
RadioUNet~\cite{levie2021radiounet}
& 0.01035 & 0.12585 \\
\hline
RMTransformer~\cite{li2025rmtransformer}
& 0.00820 & 0.08936 \\
\hline
Residual U-Net
& 0.00853 & 0.08727 \\
\hline
\textbf{OCRU-Net}
& \textbf{0.00558} & \textbf{0.05389} \\
\hline
\end{tabular}
\end{table}

The proposed method is evaluated through comparisons with three baseline schemes and an ablation study, with the results summarized in Table~\ref{tab:nn_ablation_results}. Since all the comparison schemes do not include a dedicated module for angular conditioning, they receive an 11 channels input tensor comprising 9 spatial channels and 2 angular channels of $\mathbf{A}$ defined in Fig.~\ref{fig:pa_unet_a}. These schemes therefore process angular and spatial information jointly from the initial input, whereas OCRU-Net introduces the same angular information in the final decoder. As shown in Table~\ref{tab:nn_ablation_results}, RadioUNet~\cite{levie2021radiounet} exhibits the highest prediction
error, while RMTransformer~\cite{li2025rmtransformer} and Residual U-Net achieve substantially lower errors. This improvement may be attributed to their residual connections, which facilitate the reuse and refinement of spatial features. However, the block and grid attention mechanisms incorporated into RMTransformer do not provide a consistent advantage over Residual U-Net across the two evaluation scales for the considered task. This can be explained by two factors. On the one hand, repeated convolution and downsampling already aggregate substantial spatial context over the compact $35\times45$ grid, limiting the additional benefit of block and grid attention. On the other hand, beyond spatial feature extraction, accurate EMF prediction requires modeling the nonlinear dependence of received field strength on antenna orientation and propagation environment, which is particularly relevant at positions reached exclusively through NLOS paths as discussed in Section~\ref{subsec:oc_decoder}. The OCRU-Net addresses this dependence by introducing angular conditioning after spatial feature reconstruction and using dynamic feature fusion to adapt the combination of learned transformations to each BS position and orientation.

\subsection{Modified PPO-based Actor-critic Settings and Results}
\subsubsection{Network and training settings} 
\begin{table}[!t]
\centering
\caption{Deployment scenario and PPO training settings.}
\label{tab:rl_deployment_reward_settings}
\begin{tabular}{|c|c|c|c|}
\hline
Parameter & Value & Parameter & Value \\
\hline
$P_{N}$ & \SI{-93.93}{dBm}  &
$I_{\max}$  & 50  \\
\hline
$w_C$ & $20$ &
$N_{\mathrm{ori}}$ & $16$ \\
\hline
$w_0$ & $3$ &
$w_1$ & $0.25$ \\
\hline
$w_2$ & $3$ &
$w_3$ & $1$ \\
\hline
$E_0$ & $0.20\,\mathrm{V/m}$ &
$E_1$ & $0.14\,\mathrm{V/m}$ \\
\hline
$E_2$ & $0.12\,\mathrm{V/m}$ &
$\epsilon_{\mathrm{E}}$ & $0.10$ \\
\hline
$N_{\mathrm{sc}}$ & $50$ &
$K_{\omega}$ & $18$-$45$ \\
\hline
$T$ & $360$ &
$N_{\mathrm{st}}$ & $50$ \\
\hline
$c_{\mathrm{BC}}$ & $0.05$&
$\eta_l$ & 0.0468 \\
\hline
$C_{\mathrm{th}}$ & $95\%$ &
$\gamma_{\mathrm{th}}$ & \SI{10}{dB} \\
\hline
$P_{\max}$ & \SI{200}{W} &
$\gamma$ & $0.999$ \\
\hline
$\lambda_{\mathrm{GAE}}$ & $0.95$ &
$\epsilon_{\mathrm{c}}$ & $0.1$ \\
\hline
Batch size & $256$ &
$c_{\mathrm{v}}$ & $0.5$ \\
\hline
Actor lr& $1.5\times10^{-4}$ &
Critic lr & $2\times10^{-4}$ \\
\hline
\end{tabular}
\end{table}
The main RL deployment and reward parameters are summarized in Table~\ref{tab:rl_deployment_reward_settings}. For the reward design in \eqref{eq:layout_score}, the coverage shortfall penalty weight is relatively huge and set to $w_C=20$. The EMF exposure score in \eqref{eq:emf_score} uses three low exposure reference levels and these reference levels are empirical reward shaping milestones associated with the SINR target in the coverage constraint, because the required SINR level directly affects the transmit power and the number of BSs needed for feasible coverage, thereby determining the attainable range of EMF exposure. Candidate BS positions are selected at \SI{10}{m} intervals from the urban geometry which can be observed in Fig.~\ref{fig:autobsdeploy} corresponding to building rooftop locations. 
The random trajectories are generated using the mobility model in \cite{long2026jointbsdeploymentpower}, which captures typical pedestrian behaviors such as wandering, stochastic pausing, street crossing, and window shopping, as illustrated in Fig.~\ref{fig:autobsdeploy}. The UE number dependent $\alpha_{\text{PRF}}$ values are taken from \cite{10500988}, ranging from 8.3\% to 16.3\% for $K_{\omega}\in[18,45]$. The maximum side lobe level for a uniformly excited array antenna is \SI{-13.3}{dB} relatively to the main lobe, corresponding to $\eta_l = 0.0468$ \cite{thors2017time}. Four optimization epochs are performed for each PPO update, and the entropy coefficient is linearly annealed from $5\times10^{-4}$ to $1\times10^{-4}$ during training. The considered deployment area is illustrated in Fig.~\ref{fig:nn_comparison_results}, which is partitioned into four equally sized and non-overlapping regions, each comprising $17\times22$ grid cells, to realize a straightforward evaluation of the generalization ability of the learned deployment policy. The four partitioned regions are shown in Fig.~\ref{fig:final_deployment}, where regions A-C are used for training, while the policy is evaluated in all four regions, with region D serving as the previously unseen test region. Although relatively small regions are adopted for computational tractability, the proposed framework can accommodate larger deployment areas without changing the architecture.

\subsubsection{Performance Evaluation} 
\begin{figure}[!t]
\centering
\includegraphics[width=3.2in]{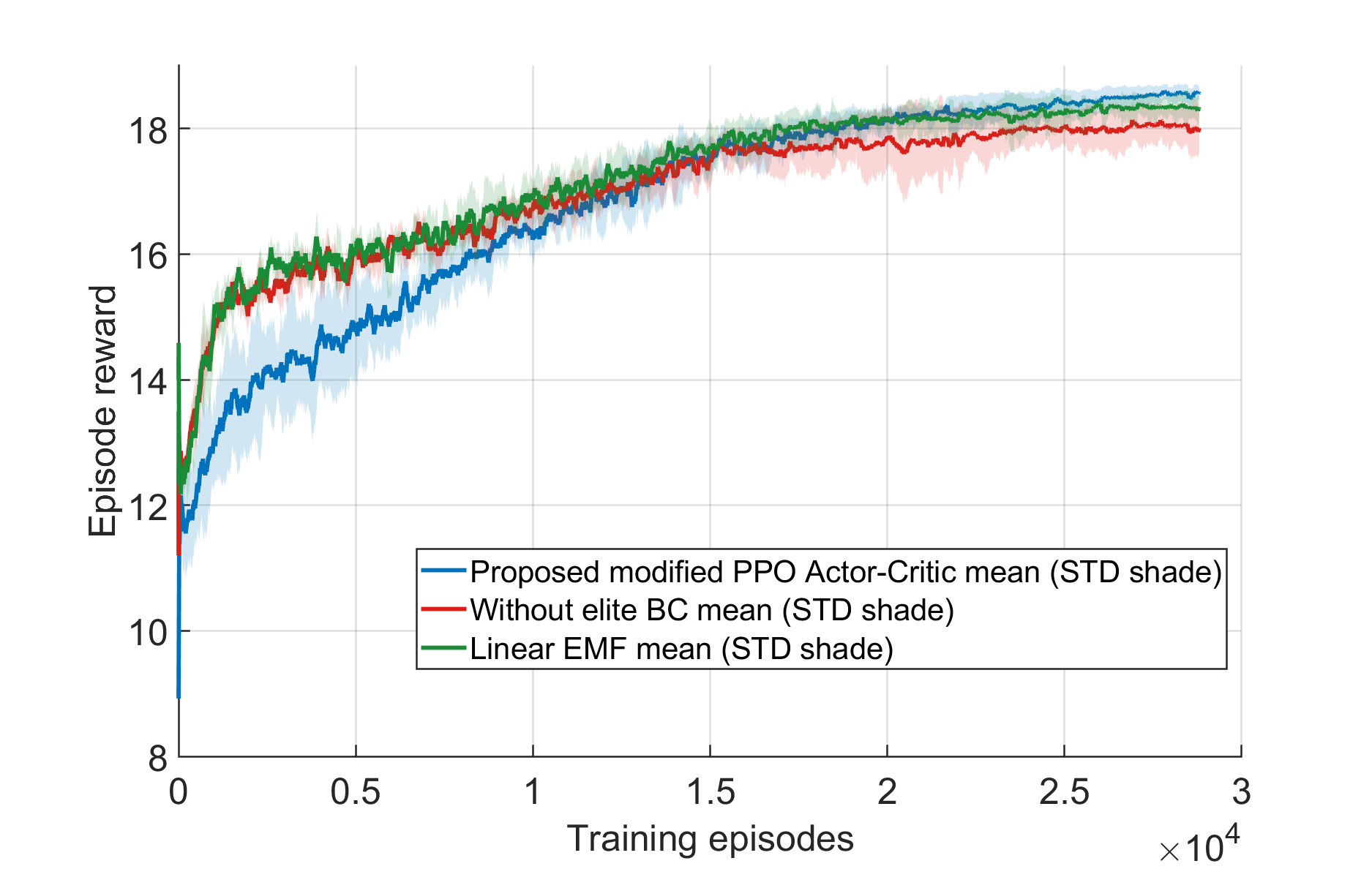}
\caption{Training performance of the proposed PPO-based BS deployment policy and ablation experiments over five independent runs.}
\label{fig:training_performance}
\end{figure}

\begin{figure}[!t]
\centering
\includegraphics[width=3.1in]{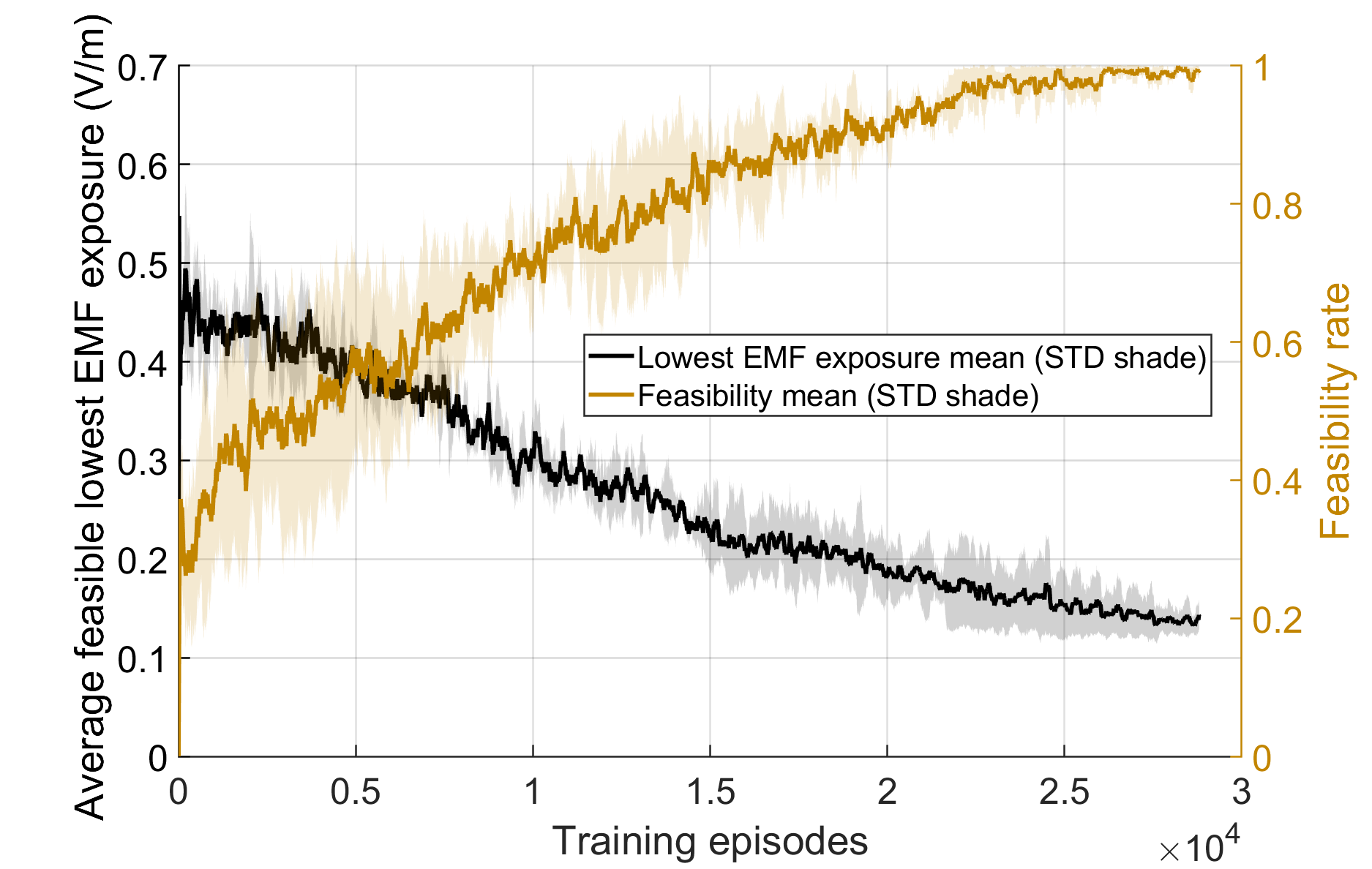}
\caption{Average feasible lowest EMF exposure over three training region and the feasibility ratio trend during training.}
\label{fig:bestRMS}
\end{figure}

Fig.~\ref{fig:training_performance} presents the training performance of the proposed modified PPO-based actor-critic BS deployment policy over 5 independent runs with different random seeds, where the solid blue curve represents the mean value and the shaded region denotes the standard deviation (std). The episode reward curve exhibits a clear increasing trend and gradually approaches a stable level after sufficient policy updates, indicating that the agent progressively learns to construct BS deployment layouts that reduce EMF exposure while satisfying the coverage constraint. The relatively large std during the early training stage can be attributed to exploration within the large action space, whereas the decreasing std in the later training stage indicates that increasingly consistent reward is achieved across different random seeds. This learning trend is further reflected in Fig.~\ref{fig:bestRMS}, which shows the evolution of the lowest feasible EMF exposure found during training averaged over three training regions and the corresponding feasibility rate. As training proceeds, the average lowest feasible EMF exposure over three regions gradually decreases to \SI{0.143}{V/m}, while the feasibility rate increases to 99.81\%, showing that the policy learns to identify lower EMF deployments while satisfying the constraints.

\begin{figure}[!t]
\centering
\includegraphics[width=3.8in]{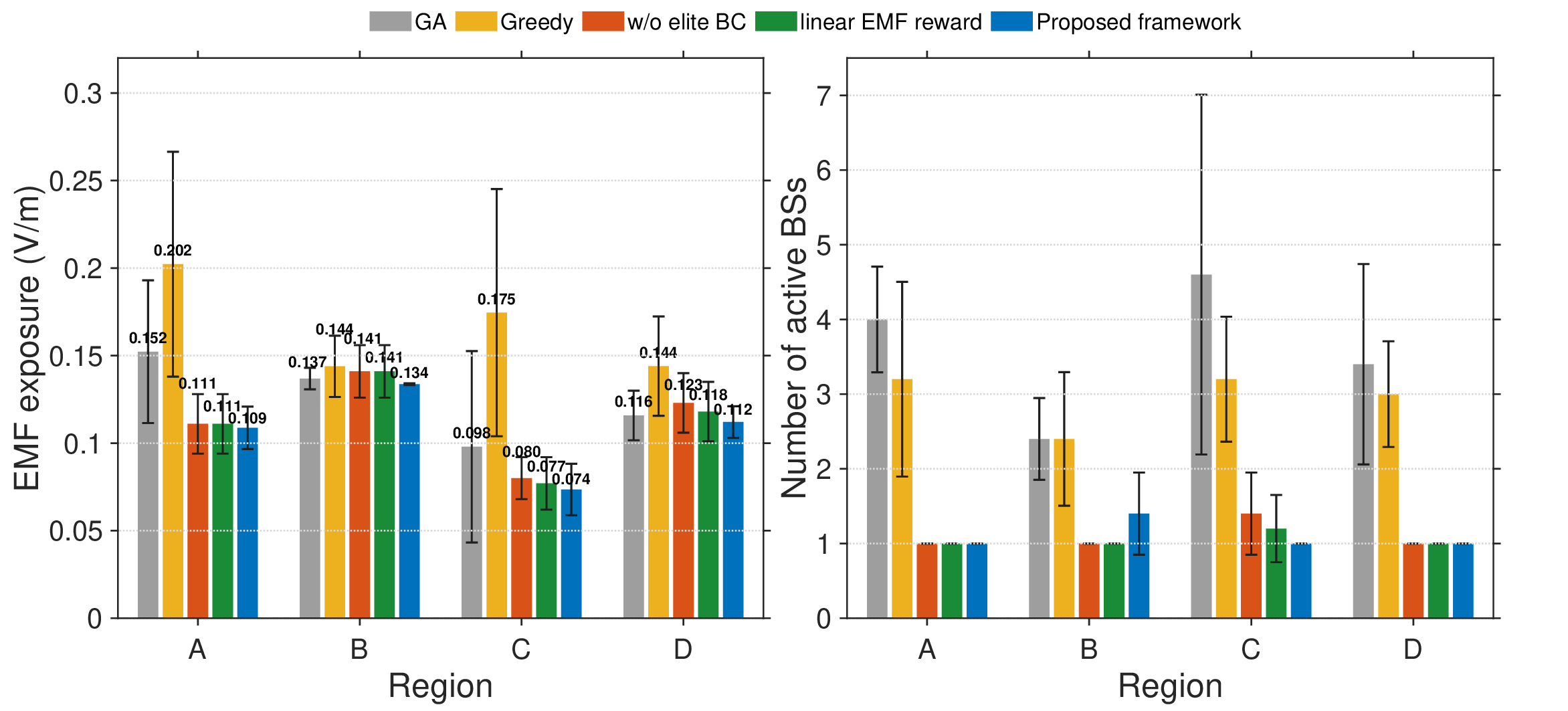}
\caption{Evaluation results using different methods for four regions. Region D is not used during training in reinforcement learning based methods.}
\label{fig:results_comparison}
\end{figure}

\begin{figure*}[!t]
\centering
\includegraphics[width=7in]{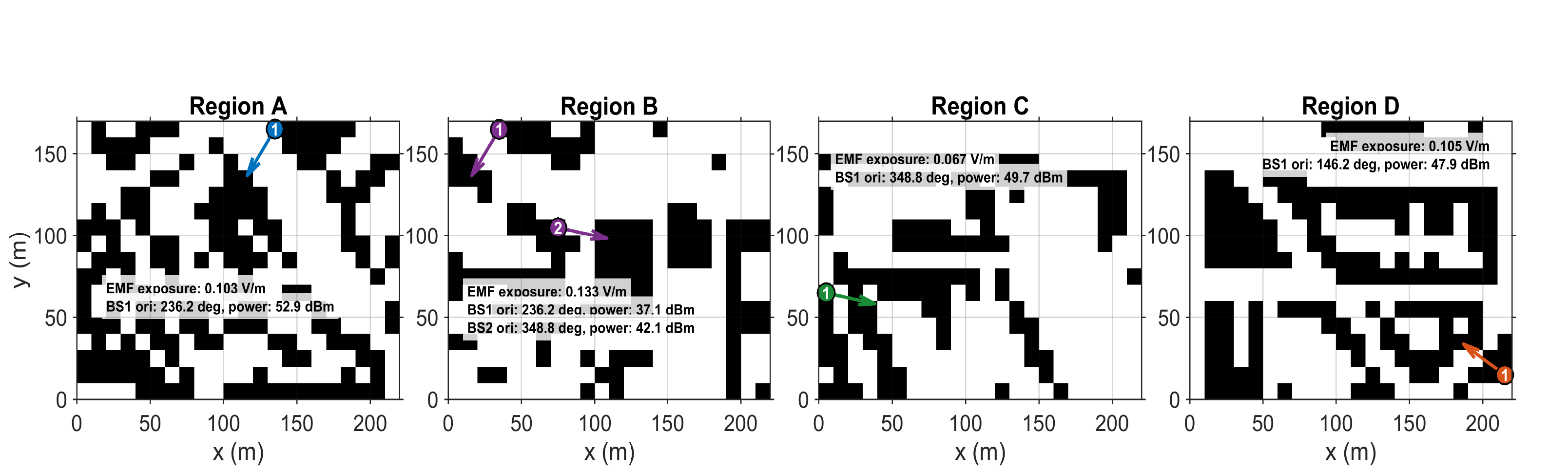}
\caption{BS deployment with the lowest EMF exposure derived by proposed modified PPO-based actor-critic algorithm.}
\label{fig:final_deployment}
\end{figure*}
The evaluation results obtained over five independent runs with different random seeds for the four considered regions are summarized in Fig.~\ref{fig:results_comparison}, which reports the average UE EMF exposure across all dynamic scenarios and the corresponding number of active BSs. The learned policy produces low EMF exposure with compact deployments, consistently selecting one BS in regions A, C, and D and an average of $1.4$ BSs in region B, since more BSs generally contribute to higher EMF exposure. 
Fig.~\ref{fig:final_deployment} visualizes the deployment with the lowest EMF exposure in each region. These deployments achieve consistently low EMF exposure across all regions, with values of \SI{0.103}{V/m}, \SI{0.133}{V/m}, \SI{0.067}{V/m}, and \SI{0.105}{V/m} for regions A, B, C, and D, respectively. For region B, the final deployment selects two BSs to share the coverage load for lower EMF exposure, allowing both BSs to operate with relatively low requested transmit power. These results indicate that the learned deployment policy can be applied across different regions and rapidly identify low exposure BS deployment layouts that satisfy the coverage requirement, even in the previously unseen region D.

For comparison, the GA and greedy baselines are evaluated under the same settings in Table~\ref{tab:rl_deployment_reward_settings} as representative heuristic and search-based deployment methods to assess the deployment quality and cross-region applicability of the proposed policy. The GA baseline uses a population size of 50, an elite count of 4, a tournament size of 3, a crossover probability of 0.8, and a mutation probability of 0.9. Using the same fitness function as in \eqref{eq:layout_score}, the lowest feasible EMF exposure encountered across all generations is retained for each of the five random seeds, and the corresponding results are reported in Fig.~\ref{fig:results_comparison}. The greedy baseline follows the Greedy Randomized Adaptive Search Procedure (GRASP), which consists of randomized greedy construction followed by local refinement \cite{almeida2022greedy}. In each repetition, a deployment is constructed by sequentially assigning each candidate BS position to either the inactive state or one of 16 antenna orientations. At each construction step, all valid actions are evaluated according to the objective in \eqref{eq:layout_score}, and one action is randomly selected from the top three ranked actions, forming an restricted candidate list (RCL) of size 3. The constructed deployment is then refined by local search, where each modification changes either the activation state or the antenna orientation of one candidate BS location. Only modifications that strictly improve the objective are accepted. This whole procedure is repeated 10 times, with at most 100 local search evaluations per repetition, and the best feasible deployment is retained. The greedy baseline is also evaluated over five different random seeds, and the corresponding results are reported in Fig.~\ref{fig:results_comparison}, which shows that both the GA and greedy baselines generally result in higher EMF exposure and higher BS numbers across the four regions.

In addition, two ablation studies are conducted to assess the contribution of the key design choices, including removing elite BC and retaining only the linear EMF term in the proposed EMF score in \eqref{eq:layout_score} using $f(\bar{E}_{\tau})=-w_0\bar{E}_{\tau}$. The training reward curves for these ablation experiments are shown in Fig.~\ref{fig:training_performance}. The complete proposed framework achieves the highest final return of 18.57, compared with 17.98 without elite BC and 18.34 with the linear EMF reward. The corresponding evaluation results are shown in Fig.~\ref{fig:results_comparison}, where both ablation variants lead to slightly higher average EMF exposure. These results indicate that both elite BC and the proposed EMF reward formulation contribute to improved training performance and final deployment quality as expected.

\subsubsection{Extension to Three-Sector Deployment} 
\begin{figure*}[!t]
\centering
\includegraphics[width=\textwidth]{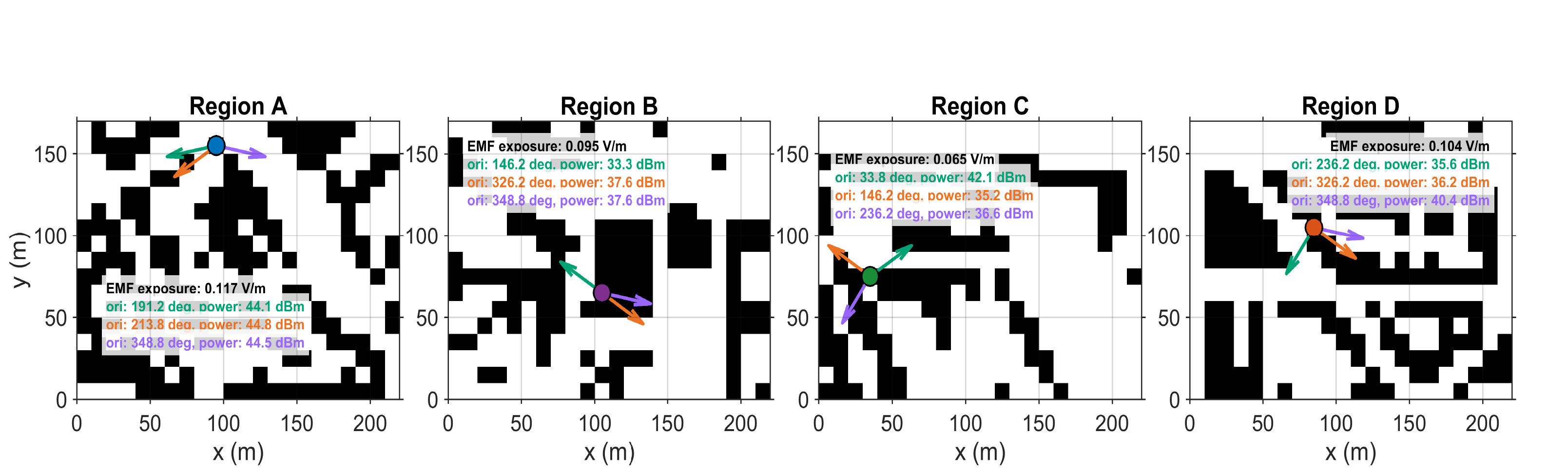}
\caption{Three-sector BS deployments achieving the lowest EMF exposure across the reported runs. Markers denote BS positions, and differently colored arrows indicate the three antenna orientations. Region D is excluded from training.}
\label{fig:final_deployment_three_sector}
\end{figure*}

Practical cellular networks commonly employ sectorized BS deployments, where three antenna arrays are co-located, providing general coverage. To evaluate the applicability of the proposed framework to this configuration, the deployment model considered above is extended to include three co-located antenna arrays per BS, each with an independently adjustable orientation. Specifically, the deployment action in Section~\ref{subsec:mdp_power} is modified to $a_{\tau}=(b_{\tau},o_{\tau,1},o_{\tau,2},o_{\tau,3},\delta_{\tau})$, where $b_{\tau}$ identifies the candidate BS position, $o_{\tau,r}$ denotes the antenna orientation of sector $r\in\{1,2,3\}$, and $\delta_{\tau}\in\{0,1\}$ retains its original definition as the toggle operation. An activation action jointly activates three antenna arrays at the selected position with their respective orientations, whereas a deactivation action removes all three arrays at that position. The required maximum transmit power is determined for each sector using Algo.~\ref{alg:power_allocation_algo}. Intracell interference among sectors at the same BS position is assumed to be sufficiently suppressed through coordinated zero-forcing precoding. Therefore, the SINR calculation still follows \eqref{eq:ue_sinr} considering intercell interference from other BS positions. The remaining simulation and training settings are retained as in Table~\ref{tab:rl_deployment_reward_settings}, and training is repeated with five random seeds. Table~\ref{tab:three_sector_results} reports the mean and std of the EMF exposure achieved by the trained framework with different seeds. Fig.~\ref{fig:final_deployment_three_sector} illustrates the deployment achieving the lowest EMF exposure in each region. In particular, a mean EMF exposure of \SI{0.1108}{V/m} is achieved in region~D without retraining while satisfying the coverage requirement. These results demonstrate that the proposed optimization framework is applicable to three-sector BS deployments and retains its ability to transfer to unseen regions without retraining.
\begin{table}[!t]
\centering
\caption{Evaluation results in three-sector deployments}
\label{tab:three_sector_results}
\renewcommand{\arraystretch}{1.15}
\begin{tabular}{lc}
\hline
Region & EMF exposure: mean $\pm$ std (V/m) \\
\hline
A & $0.1193 \pm 0.0034$ \\
B & $0.1063 \pm 0.0160$ \\
C & $0.0654 \pm 0.0003$ \\
D & $0.1108 \pm 0.0058$ \\
\hline
\end{tabular}
\end{table}

\section{Conclusion}
\label{sec:conc}
\vspace{-0.5\baselineskip}
In this paper, a generalizable EMF-aware BS deployment framework was proposed for 3D urban scenarios, aiming to minimize EMF exposure while satisfying QoS requirements. To better align with the real-world conditions, practical factors including BS power reduction, inter-cell interference, and UE mobility, were incorporated into the EMF exposure assessment model. To enable efficient E-field strength prediction, OCRU-Net was developed with a residual U-Net backbone and dynamically gated
expert feature fusion in the final decoder to jointly model the influence of antenna orientation and the propagation environment on the EMF distribution. Based on the prediction, a two-level optimization algorithm is formulated, in which the outer problem uses modified PPO-based actor-critic algorithm to optimize BS positions and antenna orientations, while the inner problem determines the transmit powers, thereby reducing the action space of the agent. The proposed agent with a candidate-wise scoring actor was then developed to learn a common policy that identifies feasible BS deployments with low EMF exposure across different regions, while elite BC was introduced to help the policy imitate high-quality deployment decisions. Numerical results showed that OCRU-Net reduced the RMSE by approximately $33.7\%$ compared with RMTransformer, while the deployment algorithm identified feasible BS deployments with lower EMF exposure than the competing optimization methods and remained effective in a region that is excluded during training. These results demonstrate the potential of the proposed framework for practical EMF-aware BS deployment and urban network planning.

\bibliography{mybibliography.bib} 

@misc{long2026jointbsdeploymentpower,
      title={Joint BS Deployment and Power Optimization for Minimum EMF Exposure with RL in Real-World Based Urban Scenario}, 
      author={Xueyun Long and Yueheng Li and Mario Pauli and Benjamin Nuss and Thomas Zwick},
      year={2026},
      eprint={2504.05017},
      archivePrefix={arXiv},
      primaryClass={eess.SP},
      url={https://arxiv.org/abs/2504.05017v2}, 
}

@article{crainic2006tackling,
  title={Tackling electrosmog in completely configured 3G networks by parallel cooperative meta-heuristics},
  author={Crainic, Teodor Gabriel and Di Chiara, Beatrice and Nonato, Maddalena and Tarricone, Luciano},
  journal={IEEE Wireless Communications},
  volume={13},
  number={6},
  pages={34--41},
  year={2006},
  publisher={IEEE}
}

@article{international1998guidelines,
  title={Guidelines for limiting exposure to time-varying electric, magnetic, and electromagnetic fields (up to 300 GHz)},
  author={International Commission on Non-Ionizing Radiation Protection and others},
  journal={Health physics},
  volume={74},
  number={4},
  pages={494--522},
  year={1998},
  publisher={LWW}
}

@INPROCEEDINGS{9753133,
  author={Zhang, Fubin and Zhou, Chen and Li, Yufeng and Xia, Guozhen and Zhu, Jianhua and Zhao, Zhengyu},
  booktitle={2021 13th International Symposium on Antennas, Propagation and EM Theory (ISAPE)}, 
  title={A GPU Acceleration Algorithm for Urban Electromagnetic Environments}, 
  year={2021},
  volume={Volume1},
  number={},
  pages={1-3},
  doi={10.1109/ISAPE54070.2021.9753133}}

@inproceedings{felbecker2012electromagnetic,
  title={Electromagnetic wave propagation in the millimeter wave band using the NVIDIA OptiX GPU ray tracing engine},
  author={Felbecker, Robert and Raschkowski, Leszek and Keusgen, Wilhelm and Peter, Michael},
  booktitle={2012 6th European Conference on Antennas and Propagation (EUCAP)},
  pages={488--492},
  year={2012},
  organization={IEEE}
}

@article{fugen2006capability,
  title={Capability of 3-D ray tracing for defining parameter sets for the specification of future mobile communications systems},
  author={Fugen, Thomas and Maurer, Jrgen and Kayser, Thorsten and Wiesbeck, Werner},
  journal={IEEE Transactions on antennas and propagation},
  volume={54},
  number={11},
  pages={3125--3137},
  year={2006},
  publisher={IEEE}
}

@INPROCEEDINGS{10500988,
  author={Joshi, Paramananda and Colombi, Davide and Xu, Bo and Di Paola, Carla and Bischoff, Jens Eilers and Zhekov, Stanislav Stefanov and Törnevik, Christer},
  booktitle={2024 18th European Conference on Antennas and Propagation (EuCAP)}, 
  title={Long-term Network-based Assessment of the Actual Output Power of Base Stations in a 5G Network}, 
  year={2024},
  volume={},
  number={},
  pages={1-5},
  doi={10.23919/EuCAP60739.2024.10500988}}

@article{xu2021actual,
  title={On actual maximum exposure from 5G multicolumn radio base station antennas for electromagnetic field compliance assessment},
  author={Xu, Bo and Colombi, Davide and T{\"o}rnevik, Christer and Ghasemifard, Fatemeh and Chen, Jiajia},
  journal={IEEE Transactions on Electromagnetic Compatibility},
  volume={63},
  number={5},
  pages={1680--1689},
  year={2021},
  publisher={IEEE}
}

@standard{IEC62232_2017,
  title        = {Determination of RF field strength, power density and SAR in the vicinity of radiocommunication base stations for the purpose of evaluating human exposure},
  organization = {International Electrotechnical Commission (IEC)},
  number       = {IEC 62232},
  edition      = {2.0},
  year         = {2017},
  month        = jun,
  address      = {Geneva, Switzerland}
}

@article{thors2017time,
  title={Time-averaged realistic maximum power levels for the assessment of radio frequency exposure for 5G radio base stations using massive MIMO},
  author={Thors, Bj{\"o}rn and Furusk{\"a}r, Anders and Colombi, Davide and T{\"o}rnevik, Christer},
  journal={IEEE Access},
  volume={5},
  pages={19711--19719},
  year={2017},
  publisher={IEEE}
}

@article{chiaraviglio2021health,
  title={Health risks associated with 5G exposure: A view from the communications engineering perspective},
  author={Chiaraviglio, Luca and Elzanaty, Ahmed and Alouini, Mohamed-Slim},
  journal={IEEE Open Journal of the Communications Society},
  volume={2},
  pages={2131--2179},
  year={2021},
  publisher={IEEE}
}

@inproceedings{valavanis2014base,
  title={Base-station location optimization for LTE systems with genetic algorithms},
  author={Valavanis, Ioannis K and Athanasiadou, Georgia and Zarbouti, Dimitra and Tsoulos, George V},
  booktitle={European Wireless 2014; 20th European Wireless Conference},
  pages={1--6},
  year={2014},
  organization={VDE}
}

@misc{ronneberger2015unetconvolutionalnetworksbiomedical,
      title={U-Net: Convolutional Networks for Biomedical Image Segmentation}, 
      author={Olaf Ronneberger and Philipp Fischer and Thomas Brox},
      year={2015},
      eprint={1505.04597},
      archivePrefix={arXiv},
      primaryClass={cs.CV},
      url={https://arxiv.org/abs/1505.04597}, 
}

@book{sutton1998reinforcement,
  title={Reinforcement learning: An introduction},
  author={Sutton, Richard S and Barto, Andrew G and others},
  volume={1},
  number={1},
  year={1998},
  publisher={MIT press Cambridge}
}

@inproceedings{lee2025autobs,
  title={Autobs: Autonomous base station deployment with reinforcement learning and digital network twins},
  author={Lee, Juhyung and Molisch, Andreas},
  booktitle={ICML 2025 Workshop on Machine Learning for Wireless Communication and Networks (ML4Wireless)},
  year={2025}
}

@misc{schulman2017proximalpolicyoptimizationalgorithms,
      title={Proximal Policy Optimization Algorithms}, 
      author={John Schulman and Filip Wolski and Prafulla Dhariwal and Alec Radford and Oleg Klimov},
      year={2017},
      eprint={1707.06347},
      archivePrefix={arXiv},
      primaryClass={cs.LG},
      url={https://arxiv.org/abs/1707.06347}, 
}

@misc{oh2018selfimitationlearning,
      title={Self-Imitation Learning}, 
      author={Junhyuk Oh and Yijie Guo and Satinder Singh and Honglak Lee},
      year={2018},
      eprint={1806.05635},
      archivePrefix={arXiv},
      primaryClass={cs.LG},
      url={https://arxiv.org/abs/1806.05635}, 
}

@misc{rajeswaran2018learningcomplexdexterousmanipulation,
      title={Learning Complex Dexterous Manipulation with Deep Reinforcement Learning and Demonstrations}, 
      author={Aravind Rajeswaran and Vikash Kumar and Abhishek Gupta and Giulia Vezzani and John Schulman and Emanuel Todorov and Sergey Levine},
      year={2018},
      eprint={1709.10087},
      archivePrefix={arXiv},
      primaryClass={cs.LG},
      url={https://arxiv.org/abs/1709.10087}, 
}

@ARTICLE{9633166,
  author={Chang, Zhaozhao and Gu, Qinghua and Lu, Caiwu and Zhang, Yanhong and Ruan, Shunling and Jiang, Song},
  journal={IEEE Transactions on Industrial Informatics}, 
  title={5G Private Network Deployment Optimization Based on RWSSA in Open-Pit Mine}, 
  year={2022},
  volume={18},
  number={8},
  pages={5466-5476},
  doi={10.1109/TII.2021.3132041}}

@article{lee2024scalable,
  title={A scalable and generalizable pathloss map prediction},
  author={Lee, Ju-Hyung and Molisch, Andreas F},
  journal={IEEE Transactions on Wireless Communications},
  volume={23},
  number={11},
  pages={17793--17806},
  year={2024},
  publisher={IEEE}
}

@inproceedings{shen2022efficient,
  title={An efficient codebook based radio parameter optimization method for mobile networks},
  author={Shen, Linzhi and Wang, Shaowei},
  booktitle={GLOBECOM 2022-2022 IEEE Global Communications Conference},
  pages={2050--2055},
  year={2022},
  organization={IEEE}
}

@inproceedings{li2025rmtransformer,
  title={RMTransformer: Accurate radio map construction and coverage prediction},
  author={Li, Yuxuan and Zhang, Cheng and Wang, Wen and Huang, Yongming},
  booktitle={2025 IEEE 101st Vehicular Technology Conference (VTC2025-Spring)},
  pages={1--5},
  year={2025},
  organization={IEEE}
}

@article{levie2021radiounet,
  title={RadioUNet: Fast radio map estimation with convolutional neural networks},
  author={Levie, Ron and Yapar, {\c{C}}a{\u{g}}kan and Kutyniok, Gitta and Caire, Giuseppe},
  journal={IEEE Transactions on Wireless Communications},
  volume={20},
  number={6},
  pages={4001--4015},
  year={2021},
  publisher={IEEE}
}

@article{prasad20223,
  title={3-D deployment and trajectory planning for relay based UAV assisted cooperative communication for emergency scenarios using Dijkstra's algorithm},
  author={Prasad, Nelapati Lava and Ramkumar, Barathram},
  journal={IEEE Transactions on Vehicular Technology},
  volume={72},
  number={4},
  pages={5049--5063},
  year={2022},
  publisher={IEEE}
}

@article{su2025jointly,
  title={Jointly optimizing deployment and antenna of base stations using hierarchical reinforcement learning},
  author={Su, Weikang and Liu, Haoqiang and Li, Tong and Lv, Xingzai and Rui, Hua and Huang, Wenzhen and Wang, Zhaocheng and Li, Yong},
  journal={ACM Transactions on Knowledge Discovery from Data},
  volume={20},
  number={1},
  pages={1--25},
  year={2025},
  publisher={ACM New York, NY}
}

@techreport{3gpp_tr38913_r18,
  author      = {{3GPP}},
  title       = {{5G; Study on Scenarios and Requirements for Next Generation Access Technologies (3GPP TR 38.913 version 18.0.0 Release 18)}},
  institution = {ETSI},
  type        = {Technical Report (TR)},
  number      = {ETSI TR 138 913 V18.0.0},
  year        = {2024},
  month       = {May},
  url         = {https://www.etsi.org/deliver/etsi_tr/138900_138999/138913/18.00.00_60/tr_138913v180000p.pdf},
  note        = {Accessed: 2026-01-06}
}

@article{rekkas2025machine,
  title={Machine Learning Based Radio Environment Maps for 4G/5G Networks},
  author={Rekkas, Vasileios P and Sotiroudis, Sotirios P and Zaharis, Zaharias D and Koudouridis, Georgios P and Sarigiannidis, Panagiotis and Karagiannidis, George K and Christodoulou, Christos G and Goudos, Sotirios K},
  journal={IEEE Transactions on Antennas and Propagation},
  year={2025},
  publisher={IEEE}
}

@article{mallik2025emf,
  title={EMF aware reinforcement learning for base station deployment using conditional GANs},
  author={Mallik, Mohammed and Villemaud, Guillaume},
  journal={IEEE Access},
  volume={14},
  pages={3806--3820},
  year={2025},
  publisher={IEEE}
}

@article{alom2018recurrent,
  title={Recurrent residual convolutional neural network based on u-net (r2u-net) for medical image segmentation},
  author={Alom, Md Zahangir and Hasan, Mahmudul and Yakopcic, Chris and Taha, Tarek M and Asari, Vijayan K},
  journal={arXiv preprint arXiv:1802.06955},
  year={2018}
}

@article{almeida2022greedy,
  title={A Greedy Randomized Adaptive Search Procedure (GRASP) for the multi-vehicle prize collecting arc routing for connectivity problem},
  author={Almeida, Luana Souza and Goerlandt, Floris and Pelot, Ronald and S{\"o}rensen, Kenneth},
  journal={Computers \& Operations Research},
  volume={143},
  pages={105804},
  year={2022},
  publisher={Elsevier}
}

@inproceedings{chen2020dynamic,
  title={Dynamic convolution: Attention over convolution kernels},
  author={Chen, Yinpeng and Dai, Xiyang and Liu, Mengchen and Chen, Dongdong and Yuan, Lu and Liu, Zicheng},
  booktitle={2020 IEEE/CVF Conference on Computer Vision and Pattern Recognition (CVPR)},
  pages={11027--11036},
  year={2020},
  organization={IEEE}
}

@article{jacobs1991adaptive,
  title={Adaptive mixtures of local experts},
  author={Jacobs, Robert A and Jordan, Michael I and Nowlan, Steven J and Hinton, Geoffrey E},
  journal={Neural computation},
  volume={3},
  number={1},
  pages={79--87},
  year={1991},
  publisher={MIT Press}
}

@ARTICLE{11368706,
  author={Li, Yueheng and Long, Xueyun and Pauli, Mario and Tian, Suheng and Wan, Xiang and Nuss, Benjamin and Jun Cui, Tie and Zhang, Haixia and Zwick, Thomas},
  journal={IEEE Transactions on Wireless Communications}, 
  title={Multi-RIS Deployment Optimization for mmWave ISAC Systems in Real-World Environments}, 
  year={2026},
  volume={25},
  number={},
  pages={11816-11833},
  doi={10.1109/TWC.2026.3657157}}

@ARTICLE{11737699,
  author={Zeng, Kaijun and Wang, Chao and Lin, Han and Wu, Yixuan and Yang, Dingcheng},
  journal={Journal of Communications and Information Networks}, 
  title={RadioUNet++: Fast SINR Map Prediction and BS Deployment Optimization for Low-Altitude Wireless Coverage via Reinforcement Learning}, 
  year={2026},
  volume={11},
  number={3},
  pages={416-429},
  doi={10.23919/JCIN.2026.11737699}}

@misc{stop5g,
  author = {{Europeans for Safe Connections}},
  title  = {{Stop 5G}: Bleib verbunden, aber gesch{\"u}tzt},
  url    = {https://signstop5g.eu/de},
  note   = {Accessed: Nov. 27, 2026}
}
\bibliographystyle{ieeetr} 

\end{document}